\documentclass{article}

\usepackage{microtype}
\usepackage{graphicx}
\usepackage{subcaption}
\usepackage{booktabs}
\usepackage{hyperref}

\usepackage[preprint]{icml2027}
\hypersetup{pdfsubject={Preprint}}

\usepackage{amsmath}
\usepackage{amssymb}
\usepackage{mathtools}
\usepackage{amsthm}
\usepackage{bm}
\usepackage[capitalize,noabbrev]{cleveref}

\theoremstyle{plain}
\newtheorem{theorem}{Theorem}[section]
\newtheorem{proposition}[theorem]{Proposition}
\newtheorem{lemma}[theorem]{Lemma}
\newtheorem{corollary}[theorem]{Corollary}
\theoremstyle{definition}

\newtheorem{assumption}[theorem]{Assumption}
\theoremstyle{remark}
\newtheorem{remark}[theorem]{Remark}

\newcommand{\E}{\mathbb{E}}
\newcommand{\Prob}{\mathbb{P}}
\newcommand{\R}{\mathbb{R}}

\newcommand{\1}{\mathbf{1}}
\newcommand{\tr}{\operatorname{tr}}
\newcommand{\Var}{\operatorname{Var}}
\newcommand{\Cov}{\operatorname{Cov}}
\newcommand{\op}{\mathrm{op}}
\newcommand{\range}{\operatorname{range}}
\newcommand{\col}{\operatorname{col}}
\newcommand{\diag}{\operatorname{diag}}
\newcommand{\sign}{\operatorname{sign}}
\newcommand{\clip}{\operatorname{clip}}
\newcommand{\TV}{\mathrm{TV}}
\newcommand{\KL}{\mathrm{KL}}
\newcommand{\Hel}{\mathrm{Hel}}
\newcommand{\EIF}{\operatorname{EIF}}
\newcommand{\Unif}{\mathrm{Unif}}
\newcommand{\eff}{\mathrm{eff}}
\newcommand{\res}{\mathrm{res}}
\newcommand{\id}{\mathrm{id}}
\newcommand{\br}{\mathrm{br}}
\newcommand{\ind}{\mathrm{ind}}
\newcommand{\emp}{\mathrm{emp}}
\newcommand{\med}{\mathrm{med}}
\newcommand{\Lreg}{\mathcal{L}}
\newcommand{\Rreg}{\mathcal{R}}
\newcommand{\Mexact}{\mathcal{M}_{\mathrm{exact}}}
\newcommand{\Skappa}{S_{\kappa}}
\newcommand{\kmin}{\kappa_{\min}}
\newcommand{\Rstar}{\mathfrak{R}^*}

\AtBeginDocument{%
  \setlength{\abovedisplayskip}{2.8pt plus 0.8pt minus 0.6pt}%
  \setlength{\belowdisplayskip}{2.8pt plus 0.8pt minus 0.6pt}%
  \setlength{\abovedisplayshortskip}{1.8pt plus 0.5pt minus 0.5pt}%
  \setlength{\belowdisplayshortskip}{1.8pt plus 0.5pt minus 0.5pt}%
}

\icmltitlerunning{Target-Specific Semi-Supervised Learning under Complementary Label Coverage}

\begin{document}

\twocolumn[
  \icmltitle{Target-Specific Semi-Supervised Learning under\texorpdfstring{\\}{ }Complementary Label Coverage}

  \begin{icmlauthorlist}
    \icmlauthor{Hengyao Xu}{xju}
    \icmlauthor{Tao Tan}{xju}
  \end{icmlauthorlist}

  \icmlaffiliation{xju}{College of Mathematics and Systems Science, Xinjiang University, Urumqi, Xinjiang, China}
  \icmlcorrespondingauthor{Hengyao Xu}{xuhengyao@stu.xju.edu.cn}
  \icmlcorrespondingauthor{Tao Tan}{ttan303@xju.edu.cn}

  \icmlkeywords{Semi-Supervised Learning, Missing At Random, Minimax Theory, Complementary Label Coverage, Data Fusion}

  \vskip 0.14in
]

\printAffiliationsAndNotice{}

\begin{abstract}
Multi-site predictive models often face \emph{complementary label coverage}, where each site's labeling propensity vanishes on positive-measure regions while their union covers deployment support. Such structural zeros disable single-site importance weighting and block local baseline extrapolation. In a general multi-site partially linear model, we establish point identification, sharp partial-identification intervals, a fiber $\TV=0$ minimax lower bound, and the full-rank efficient influence function. In a two-site continuous Missing-At-Random experiment with uneven overlap $(\kappa_j)_{j=1}^d$, radii $(A,B)$, and a scalar predictor, the minimax excess risk scales as $1/n + \min\{A^2B^2,\, B^2/(n\kmin) + A^2/T + \Skappa/(nT)\}$. This rate separates $\kmin$ from the cumulative inverse overlap $\Skappa$, which couples labeled and unlabeled samples. We further uncover a sharp adaptation dichotomy: unknown $(\kappa_j)_{j=1}^d$ and $H_0$ cost zero logarithmic penalty, whereas unknown $(A,B)$ incur a tight worst-case $\Theta(\log n)$ constrained-risk penalty with no extra $\log d$ factor, attained by a shared-$\hat b$ sign-gated median-of-means estimator. Simulations verify these transitions; same-baseline ablations on nonlinear, ACS, and PovertyMap data map empirical boundaries.
\end{abstract}

\section{Introduction}
\label{sec:intro}

Predictive models trained across multiple hospitals, registries, or regional surveys rarely observe labeled outcomes over the same covariate subpopulations. Site $A$ may annotate one clinical or geographic stratum while site $B$ annotates another, with both labeling only a narrow shared band. Under this \emph{complementary label coverage}, each site's labeling propensity $\pi_k(X)$ vanishes on sets of positive measure, while the union of labeled subpopulations still covers the deployment support.

\begin{figure*}[t]
  \centering
  \includegraphics[width=0.90\textwidth]{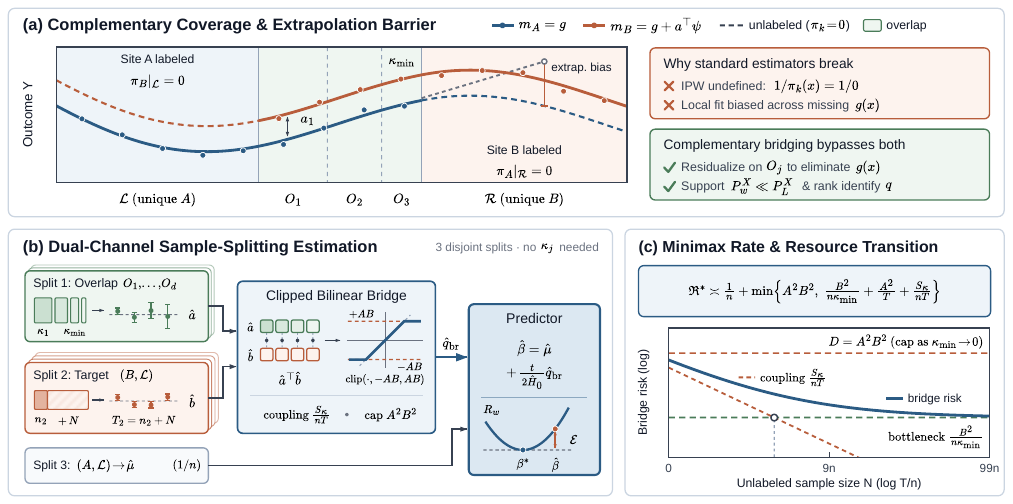}
  \vspace{3pt}
  \caption{Mechanism overview of complementary label coverage. (a) Each site leaves one unique region unlabeled ($\pi_A|_{\Rreg} = \pi_B|_{\Lreg} = 0$), breaking IPW and local extrapolation of the shared nonlinear baseline $g(x)$, while residualization on uneven overlap bands $O_1,\dots,O_d$ isolates the linear contrast $a$. (b) Sample splitting decouples $\hat a$ (Half~1 overlap), target sensitivity $\hat b$ (Half~2 plus $N$ unlabeled at site~$B$), and baseline $\hat\mu$ (Half~2 at site~$A$); Theorem~\ref{thm:adapt-k} replaces known $(\kappa_j), H_0$ with empirical counts, and Theorem~\ref{thm:adapt-ab} removes $(A,B)$ via paired block gating. (c) The minimax rate separates $\kmin$ from $\Skappa$; increasing $N$ compresses $\Skappa/(nT)$ until the labeled bottleneck $B^2/(n\kmin)$ dominates, capped at $D=A^2B^2$.}
  \label{fig:concept}
\end{figure*}

Structural zeros disable standard importance-weighted estimators and ask a fundamental statistical question: \emph{when does cross-site bridging actually help, when do unlabeled covariates reduce risk, and what is the cost of adapting without prior knowledge of overlap or signal radii?} When sites share an unknown baseline $g(X)$ up to a finite-dimensional contrast, bridging across the overlap band recovers the target predictor, yet weak overlap couples cross-site shifts $a \in \R^d$ (size $n\kappa_j$) to target sensitivity $b \in \R^d$ (size $T = n + N$; Figure~\ref{fig:concept}).

In an exact continuous Missing-At-Random (MAR) experiment $\Mexact$ with overlap profile $(\kappa_j)_{j=1}^d$, Euclidean bounds $\|a\|_2 \le A$, $\|b\|_2 \le B$, and a scalar global predictor, we prove that the minimax excess prediction risk over all measurable estimators satisfies
\[
  \Rstar \;\asymp\; \frac{1}{n} + \min\!\left\{A^2 B^2,\; \frac{B^2}{n \kmin} + \frac{A^2}{T} + \frac{\Skappa}{nT}\right\},
\]
where $\kmin = \min_j \kappa_j$ and $\Skappa = \sum_{j=1}^d \kappa_j^{-1}$.

This rate separates worst-case and aggregate overlap geometry. The weakest coordinate $\kmin$ governs the first-order bridging rate $B^2/(n\kmin)$, whereas the cumulative inverse overlap $\Skappa$ drives the bilinear coupling term $\Skappa/(nT)$. Because $\Skappa/(nT)$ binds labeled and unlabeled sample sizes multiplicatively, adding unlabeled target covariates compresses the coupling in moderate-to-high dimensions until the labeled bottleneck $B^2/(n\kmin)$ dominates. At vanishing overlap ($\kappa_j = 0$), the bridge rate saturates continuously at $A^2 B^2$, uniting weak-overlap estimation and partial identification.

The paper characterizes these limits across three parts. First, in a general multi-site partially linear model (Section~\ref{sec:general}), we establish identification, sharp partial-identification intervals, a fiber $\TV=0$ lower bound, stability asymmetry (Proposition~\ref{prop:ident}), and the full-rank regular-model EIF, a rank-deficient counterexample, and the orthogonal bridge score (Proposition~\ref{prop:eif-oc}). Second, under $\Mexact$ (Sections~\ref{sec:main-theory}--\ref{sec:proof-arch}), we prove matching minimax bounds (Theorem~\ref{thm:minimax}), show that adapting to unknown $(\kappa_j)_{j=1}^d$ and $H_0$ is \emph{free} with pointwise active-support risk rates (Theorem~\ref{thm:adapt-k}), and prove that removing radii $(A,B)$ adds a tight $\Theta(\log n)$ constrained-risk penalty on both overlap channels with no extra $\log d$ factor (Theorem~\ref{thm:adapt-ab}), alongside allocation and scaling boundaries (Corollaries~\ref{cor:uniform} and~\ref{cor:regime}). Third, simulations verify phase transitions and finite-sample gate behavior, while nonlinear structural-zero, ACS CA/NY \citep{ding2021folktables}, and WILDS PovertyMap \citep{koh2021wilds} benchmarks test both sides of our operating boundaries (Section~\ref{sec:experiments}).

\subsection{Related Work}
\label{sec:related}

Classical semi-supervised theory characterizes when unlabeled covariates aid mean and regression estimation \citep{chakrabortty2018ease,zhang2019means,azriel2022ssl}, while doubly robust MAR methods \citep{bang2005dr,zhang2023mar} require strict positivity. Decaying-overlap extensions \citep{khan2010irregular,zhang2026dmar,testa2026decay} relax uniform lower bounds yet exclude positive-measure structural zeros on individual sites and target low-dimensional asymptotic inference. Distributed semi-supervised optimization \citep{tu2024glm,tu2024sparse} and prediction-powered inference \citep{angelopoulos2023ppi,angelopoulos2023ppiplus,fisch2024stratppi,zrnic2024active} operate within a shared support or leverage auxiliary predictors, rather than bridging disjointly labeled strata.

Semiparametric data fusion integrates heterogeneous sources under point identification and asymptotic regularity \citep{graham2025fusion,hu2023fusion,han2025face}, weakly aligned anchor sites \citep{li2023fusion,li2025weak}, blockwise missingness \citep{huang2025block}, or budgeted collection \citep{harding2026budget}. Transfer learning and covariate-shift theory \citep{kpotufe2021marginal,uehara2020offpolicy,li2022translasso,cai2021transfer,pathak2022covariate,cai2024transfer} establishes minimax rates under target labels or continuous support-mismatch exponents, and federated semi-supervised learning \citep{mcmahan2017fedavg,bai2024feddure,zhang2023fedo} studies decentralized aggregation. To our knowledge, prior work does not derive finite-sample minimax prediction rates under site-level structural zeros and uneven directional overlap.

Methodologically, we connect to partial identification \citep{manski1990bounds,khan2024overlap}, overlap-free optimal recovery \citep{donoho1994seor,mou2022offpolicy,mou2023instance}, partially linear orthogonality \citep{robinson1988root,chernozhukov2018dml,chernozhukov2022riesz}, iterative regularization \citep{engl1996regularization}, and additive matrix completion \citep{chen2024missing}. Prior recovery bounds target single-channel functionals; our lower bounds adapt mixture priors \citep{robins2009minimax,robins2017minimax,collier2017minimax,singh2018inner} and constrained risk inequalities \citep{brown1996constrained} to two-channel complementary coverage with random counts.

\section{Multi-Site Setup and Semiparametric Limits}
\label{sec:general}

Consider $K \ge 2$ heterogeneous sites indexed by $S \in [K]$ with observed-pool site weights $\gamma \in \Delta_{K-1}$ ($\gamma_k > 0$). At site $k$, covariates $X \in \mathcal{X}$ follow density $p_k$, and label indicator $R \in \{0,1\}$ obeys MAR propensity $\pi_k(x) := \Prob(R=1 \mid X=x, S=k) \in [0,1]$. Let $P_L$ be the labeled law $(X,S,Y) \mid R=1$ induced by $(\gamma, p_k, \pi_k)$, and let $P_w$ be the target mixture induced by deployment weights $w \in \Delta_{K-1}$ with covariate marginal $P_w^X$ and joint $(X,S)$ marginal $P_w^{X,S}$. Complementary coverage allows each $\pi_k$ to vanish on positive-measure sets while enforcing $P_w^X \ll P_L^X$, with density ratio $\rho_w(X) := dP_w^X / dP_L^X(X)$. A single observation $O$ is drawn from the mixture putting probability $p_{\mathrm{lab}} \in (0,1)$ on a labeled draw $(X,S,Y) \sim P_L$ and probability $p_{\mathrm{tgt}} = 1 - p_{\mathrm{lab}}$ on a target-pool draw $(X,S) \sim P_w^{X,S}$.

Outcomes share an unknown baseline $g \in \mathcal{G}$ up to a structured linear shift:
\begin{multline}
  Y = g(X) + D_S^\top \alpha + \sigma_S(X)\varepsilon, \\
  \E[\varepsilon \mid X, S] = 0, \quad \E[\varepsilon^2 \mid X, S] = 1,
\end{multline}
where $D_S := (Q^\top e_S) \otimes \psi(X) \in \R^d$ uses a Helmert contrast matrix $Q \in \R^{K \times (K-1)}$ and shift basis $\psi(X) \in \R^r$ ($d = (K-1)r$), with $\|\alpha\|_2 \le A$. Write $m_k(x) := g(x) + D_k(x)^\top \alpha$.

For a prediction basis $\varphi(X) \in \R^p$ with $H_w := \E_w[\varphi(X)\varphi(X)^\top] \succ 0$, the target minimizer of $R_w(f_\beta) := \E_w[(Y - \beta^\top\varphi(X))^2]$ is $\beta^* = H_w^{-1} q$, where $q := \E_w[\varphi(X) m_S(X)]$. Any estimate $\hat q = H_w \hat\beta$ incurs excess prediction risk $\mathcal{E}(\hat\beta) = \|\hat q - q\|_{H_w^{-1}}^2$.

Residualizing on $P_L$ eliminates $g$. Let $c(X) := \E_L[D_S \mid X]$, $l(X) := \E_L[Y \mid X]$, and $Z := D_S - c(X)$. Since $l(X) = g(X) + c(X)^\top \alpha$ on the labeled support, we get $J_L \alpha = r_L$ with $J_L := \E_L[Z Z^\top]$ and $r_L := \E_L[Z(Y - l(X))]$, and
\begin{multline}
  q = \E_w[\varphi(X) l(X)] + B_w^\top \alpha, \\
  B_w := \E_w\bigl[(D_S - c(X))\varphi(X)^\top\bigr].
\end{multline}
Let $\Theta := \{(g,\alpha) : g \in \mathcal{G},\, \|\alpha\|_2 \le A\}$ with $\mathcal{G} \ne \emptyset$ closed under $g \mapsto g + c_v$ for all $v \in \ker(J_L)$, where $c_v(x) := D_k(x)^\top v$ on site $k$'s labeled support (site-independent $P_L$-a.s.\ by $v^\top J_L v = 0$), and assume finite second moments for $(Y, \varphi, \psi)$ under $P_L$ and $P_w$. For a given data-compatible law $P_{\mathrm{obs}}$ fixing the design and conditional residual law (hence $(l, c, J_L, r_L)$), set $\alpha_0 := J_L^+ r_L$, $A_{\eff} := \sqrt{A^2 - \|\alpha_0\|_2^2}$, and let $\Theta(P_{\mathrm{obs}}) := \{(g,\alpha) \in \Theta : P_{g,\alpha} = P_{\mathrm{obs}}\}$.

\begin{proposition}
\label{prop:ident}
Assume $P_w^X \ll P_L^X$ and independent draws from $P_L$ and $P_w^{X,S}$.
\begin{enumerate}
  \item[(a)] For a given data-compatible $P_{\mathrm{obs}}$ with $A_{\eff} > 0$ (or for $A > 0$ uniformly over all $P_{\mathrm{obs}}$ induced by $\Theta$), $q$ is point-identified if and only if $\col(B_w) \subseteq \range(J_L)$, equivalently $P_{\ker(J_L)} B_w = 0$.
  \item[(b)] For any $u \in \R^p$, the sharp identified set for $u^\top q$ over $\Theta(P_{\mathrm{obs}})$ is
  \begin{equation}
    \Bigl[ u^\top \bigl(\E_w[\varphi l] + B_w^\top \alpha_0\bigr) \;\pm\; A_{\eff}\, \|P_{\ker(J_L)} B_w u\|_2 \Bigr].
  \end{equation}
  \item[(c)] Whenever $P_{\ker(J_L)} B_w \ne 0$, every measurable estimator $\delta$ of $q$ satisfies the fiber lower bound
  \begin{multline}
    \inf_{\delta} \sup_{(g,\alpha)\in\Theta(P_{\mathrm{obs}})} \E\bigl[\|\delta - q\|_{H_w^{-1}}^2\bigr] \\
    \;\ge\; A_{\eff}^2 \bigl\|H_w^{-1/2} B_w^\top P_{\ker(J_L)}\bigr\|_{\op}^2.
  \end{multline}
  Since $\mathcal{G} \ne \emptyset$, evaluating at any $(g,0) \in \Theta$ gives the global $\sup_\Theta$ lower bound with $A^2$ replacing $A_{\eff}^2$.
  \item[(d)] Set $\Delta_{\id}(w) := A \|H_w^{-1/2} B_w^\top P_{\ker(J_L)}\|_{\op}$. For fixed $P_L$ and site covariate laws $(p_k)$, and $w, w' \in \Delta_{K-1}$ preserving coverage, finite moments, and $H_{w'} \succ 0$,
  \begin{equation}
    |\Delta_{\id}(w')\!-\!\Delta_{\id}(w)| \le A\|H_{w'}^{-1/2}\!B_{w'}^\top\!-\!H_w^{-1/2}\!B_w^\top\|_{\op},
  \end{equation}
  so $\Delta_{\id}(w)$ is Lipschitz in $w$ whenever $\inf_{w'\in\Delta_{K-1}}\lambda_{\min}(H_{w'}) > 0$, yet can jump discontinuously when $J_L$ loses rank.
\end{enumerate}
\end{proposition}

Proposition~\ref{prop:ident} (proved in Appendix~\ref{app:prop-ident}) exposes a sharp asymmetry: the partial-identification gap varies smoothly with target weights $w$ under uniform Gram conditioning, yet can jump discontinuously when $J_L$ loses rank. Finite-sample theory under weak overlap must therefore treat $J_L$ as potentially singular.

\begin{assumption}[Full-rank regular model]
\label{assump:regular}
Assume $P_w^X \ll P_L^X$, $\E_L[\rho_w^2(X)] < \infty$, $\varphi, \psi, g \in L_\infty(P_L^X)$, $\|\alpha\|_2 < A$, full-rank $J_L \succ 0$, fixed known deployment weights $w \in \Delta_{K-1}$, strict interior variance bounds $\underline{\sigma}^2 < \operatorname*{ess\,inf}_{P_L}\sigma_S^2(X) \le \operatorname*{ess\,sup}_{P_L}\sigma_S^2(X) < \overline{\sigma}^2$, and $\E_L[\varepsilon_{\res}^2\1\{|\varepsilon_{\res}|\le M_0\} \mid X, S] \ge c_0$ $P_L$-a.s.\ for some $M_0<\infty, c_0>0$ (e.g., under a uniform $(2+\delta)$-th conditional moment bound). Assume $\mathcal{G}$ admits all local perturbations $g+t\dot g$ ($\dot g \in L_\infty(P_L^X)$) and $\{p_{w,k}\}_{k=1}^K$ admits all bounded site-centered tilts $(1+t s_w)p_{w,k}$ variationally independent of $P_L$.
\end{assumption}

\begin{proposition}
\label{prop:eif-oc}
Under Assumption~\ref{assump:regular} in the unrestricted heteroscedastic conditional-mean model:
\begin{enumerate}
  \item[(a)] Along regular bounded-score DQM submodels $\mathcal{C}_{\mathrm{reg}}$ with locally bounded target likelihood ratio ($\sup_{|t|\le\epsilon}\|dP_{w,t}^{X,S}/dP_w^{X,S}\|_\infty<\infty$) and $L_2(P_w)$-differentiable mean path $\dot m_S = \dot g + D_S^\top\dot\alpha = \E_L[\varepsilon_{\res} s_{Y\mid X,S}\mid X,S]$ ($P_L$-a.s.), $q$ is pathwise differentiable with efficient influence function (canonical in $\overline{\mathcal{T}}_{\mathrm{reg}}$)
  \begin{multline}
    \EIF(O) = \frac{\1\{\text{labeled}\}}{p_{\mathrm{lab}}}\, h_{w,\omega}(X,S)\,\varepsilon_{\res} \\
    + \frac{\1\{\text{target pool}\}}{p_{\mathrm{tgt}}}\bigl(\varphi m_S - \E_w[\varphi m_S \mid S]\bigr),
  \end{multline}
  where $\varepsilon_{\res} := Y - m_S(X)$ and $h_{w,\omega}$ (Appendix~\ref{app:prop-eif-oc}) reduces at a homoscedastic law $\sigma_S \equiv \sigma$ to $h_w(X,S) := \rho_w(X)\varphi(X) + B_w^\top J_L^{-1} Z$ (centered at $q$ if $w$ is also unknown under an unrestricted target pool $P_w^{X,S}$).
  \item[(b)] For the bridge score $\chi(O; l, c, \alpha) := Z(Y - l(X) - Z^\top \alpha)$ evaluated at fixed or out-of-fold $(\hat l, \hat c, \hat\alpha)$ with $\delta l := \hat l - l$, $\delta c := \hat c - c$, $\delta\alpha := \hat\alpha - \alpha$,
  \begin{multline}
    \E_L\bigl[\chi(O; \hat l, \hat c, \hat\alpha)\bigr] = -J_L\,\delta\alpha + \E_L[\delta c\,\delta l] \\
    - \E_L[\delta c\,\delta c^\top]\alpha - \E_L[\delta c\,\delta c^\top]\delta\alpha.
  \end{multline}
\end{enumerate}
\end{proposition}

Part (b) recovers the classical partially linear orthogonality expansion \citep{robinson1988root,chernozhukov2018dml}: first-order labeled errors in $(l,c)$ vanish, though $-J_L\delta\alpha$ and target plug-in terms $\E_w[\varphi\delta l]$ and $(\hat B_w - B_w)^\top\alpha$ remain first order. Importantly, full-rank $J_L \succ 0$ cannot be weakened to mere point identification $P_{\ker(J_L)} B_w = 0$: Appendix~\ref{app:prop-eif-oc} exhibits a complementary-coverage instance with $J_L = B_w = 0$ where $q = 0$ is point-identified, yet $m_S(X)$ on the unlabeled target pool depends on the unidentifiable representative $\alpha$ and fixed-$w$ target perturbations break identification.

\begin{remark}
\label{rem:oc-split}
Applying a one-step orthogonal update with ridge penalty $\eta > 0$ to $\hat\alpha_0 = (J_L+\eta I)^{-1}r$ yields $\hat\alpha_{\mathrm{OC}} = (J_L+\eta I)^{-2}(J_L+2\eta I)r$, replacing the ridge filter $g_{\mathrm{ridge}}(\lambda) = (\lambda+\eta)^{-1}$ by the iterated Tikhonov filter $g_{\mathrm{OC}}(\lambda) = (\lambda+2\eta)(\lambda+\eta)^{-2}$ \citep{engl1996regularization}. Under the Gaussian bridge model $r \sim \mathcal{N}(F\alpha, F)$ ($A > 0$, $\|\alpha\|_2 \le A$, estimating $b^\top\alpha$ with nonzero coordinates on distinct positive eigenvalues $f_1 \ne f_2 > 0$; zero-eigenvalue coefficients are non-unique), $g_{\mathrm{OC}}$ cannot match the unique linear minimax filter $(f + A^{-2})^{-1}$ \citep{donoho1994seor} at $\eta = A^{-2}$ or simultaneously on two distinct positive eigenvalues for any $\eta > 0$. However, at $\eta = A^{-2}$ the per-coordinate MSE ratio is $1 + u_j/(1+u_j)^2 \le 1.25$ ($u_j = A^2 f_j$), so the overall multi-coordinate ratio (a risk-weighted average) stays $\le 1.25$ and approaches $1$ as $\max_j f_j \to 0^+$; symmetric $K$-fold cross-fitting (for fixed $J_L$) preserves this exact operator without extra split variance (Appendix~\ref{app:prop-eif-oc}). Thus, regularized orthogonal correction incurs only a bounded constant penalty here; the primary finite-sample bottleneck lies instead in the coupling between unknown bridge and target channels analyzed next.
\end{remark}

\section{Minimax Risk under Complementary Coverage}
\label{sec:main-theory}

To obtain exact non-asymptotic rates over all measurable estimators, including uneven overlap across coordinates and both labeled and unlabeled sample sizes, we analyze an explicit continuous-covariate MAR experiment.

\subsection{Exact MAR Experiment}
\label{sec:exact-model}

Consider two equal-weight sites $A$ and $B$ ($w_A = w_B = 1/2$). Each site observes $n \ge 2$ i.i.d.\ base samples $(X_i, R_i, R_i Y_i)$ plus $N \ge 0$ unlabeled covariates $X_i$ from the same site covariate distribution, yielding $T := n + N$ total observations per site, independent across individuals and sites. Partition $\mathcal{X} = \Lreg \sqcup \Rreg \sqcup \bigsqcup_{j=1}^d O_j$ into disjoint continuous regions, where $X = (C, U, W)$ comprises a region indicator $C$, $U \in (-1,1)$, and $W \in (-1,1)^d$.

Fix $t = 1/4$ and overlap probabilities $\kappa_1,\dots,\kappa_d \ge 0$ with $\kappa := \sum_{j=1}^d \kappa_j \le 1/4$. For each individual at site $S$, first draw $C$ from
\begin{alignat}{3}
  \Prob_A(\Lreg) &= 1\!-\!\kappa\!-\!t, &\quad \Prob_A(O_j) &= \kappa_j, &\quad \Prob_A(\Rreg) &= t, \nonumber \\
  \Prob_B(\Lreg) &= t, &\quad \Prob_B(O_j) &= \kappa_j, &\quad \Prob_B(\Rreg) &= 1\!-\!\kappa\!-\!t.
\end{alignat}
Draw $U \sim \Unif(-1,1)$, $|W_1|,\dots,|W_d| \stackrel{\text{i.i.d.}}{\sim} \Unif(0,1)$, and $\varepsilon \sim \mathcal{N}(0,1)$ mutually independently and independently of $(S, C)$. Conditional on $(S,C)$ and independently of $(U, |W|, \varepsilon)$, draw signs $V \in \{\pm 1\}^d$ independently across coordinates with $\Prob(V_j = 1 \mid B, \Lreg) = (1+b_j)/2$ ($\|b\|_2 \le B \le 1/2$) and $V \sim \Unif\{\pm 1\}^d$ on all other site-region pairs, setting $W_j = V_j |W_j|$. In base samples, site $A$ labels $\Lreg \cup \bigcup_{j=1}^d O_j$ ($\pi_A|_{\Rreg} = 0$) and site $B$ labels $\Rreg \cup \bigcup_{j=1}^d O_j$ ($\pi_B|_{\Lreg} = 0$).

Take $\psi(X) = e_j$ on $O_j$, $\psi(X) = V$ on $\Lreg \cup \Rreg$, and $\varphi(X) = \1_{\Lreg \cup \Rreg}$. Responses follow
\begin{multline}
  m_A(X) = g(X), \quad m_B(X) = g(X) + a^\top \psi(X), \\
  Y = m_S(X) + \varepsilon,
\end{multline}
with $\varepsilon \stackrel{\text{i.i.d.}}{\sim} \mathcal{N}(0,1)$ and shared baseline $g|_{\Lreg} = \mu + h(U)$, $g|_{\Rreg} = \mu + h(U) - a^\top V$, and $g|_{O_j} = \nu_j + h(U)$. Because only site $B$ observes labels on $\Rreg$, a nonparametric baseline $g|_{\Rreg}$ can absorb any linear function of $V$ on $\Rreg$. Setting $g|_{\Rreg} = \mu + h(U) - a^\top V$ instantiates this exact identifiability barrier: labeled responses on $(B, \Rreg)$ reveal $\mu + h(U)$ without leaking $a$, forcing all information about $a$ through the overlap bands $O_1,\dots,O_d$. The parameter space imposes $\|a\|_2 \le A \le 1$, $\|b\|_2 \le B \le 1/2$, $\mu, \nu_j \in [-1,1]$, $|h(U)| \le 1$, and $\E[h(U)] = 0$, with $(A,B)$, region indicators, and $\psi$ known and $(\mu, \nu, h, a, b)$ unknown.

For the scalar predictor $f_\beta(X) = \beta \varphi(X)$, the target Gram scalar is $H_0 := 1 - \kappa \in [3/4, 1]$. On $(A,\Rreg)$, $\E[a^\top V]=0$; on $(B,\Lreg)$, the shift contributes $(t/2)a^\top b$. Thus
\begin{equation}
  \beta^* = \mu + \frac{t}{2H_0} a^\top b, \qquad \mathcal{E}(f_{\hat\beta}) = H_0(\hat\beta - \beta^*)^2.
\end{equation}

\emph{Relation to Section~\ref{sec:general}.} With $K=2$, $\gamma_k = w_k = 1/2$, $Q = (-1,1)^\top/\sqrt{2}$, $\alpha = a/\sqrt{2}$ (radius $A/\sqrt{2}$), and $\tilde g := g + \frac{1}{2}a^\top\psi$, this design reproduces Section~\ref{sec:general}'s population moment identities: $Z|_{\Lreg\cup\Rreg}=0$, $Z|_{O_j}=\pm e_j/\sqrt{2}$, $J_L = \frac{1}{2(1-t)}\diag(\kappa_j)$, and $B_w = \frac{t}{\sqrt{2}}b$ ($B_w^\top\alpha = \frac{t}{2}a^\top b$). Because Section~\ref{sec:main-theory} fixes per-site sample sizes $(n,N)$ and couples $g|_{\Rreg}$ to $a$, its identified set and finite-sample rates are derived directly from $\Mexact$.

\begin{figure*}[t]
  \centering
  \includegraphics[width=0.82\textwidth]{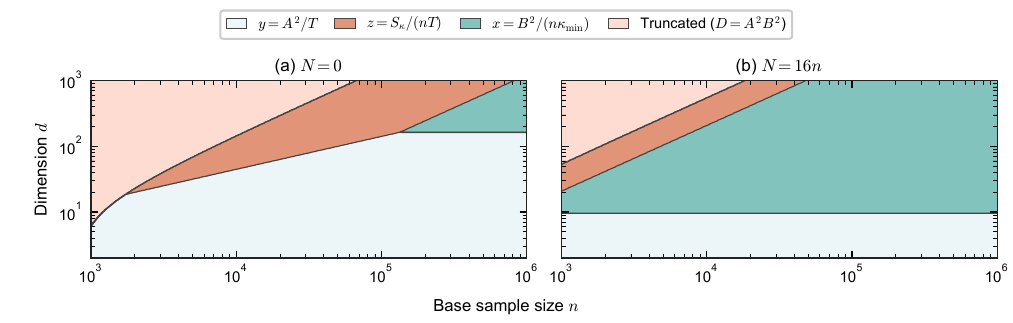}
  \vspace{2pt}
  \caption{Analytic dominant rate regimes of Theorem~\ref{thm:minimax} in log-log $(n, d)$ coordinates ($\kappa = 0.2$, $A = 1$, $B = 0.035$) at (a) $N = 0$ and (b) $N = 16n$. Expanding unlabeled data shrinks the coupling regime $z = \Skappa/(nT)$ in favor of labeled bridging $x = B^2/(n\kmin)$ and expands the non-truncated region.}
  \label{fig:phase}
\end{figure*}

\subsection{Estimators and Finite-Sample Moments}
\label{sec:estimator}

Split observations using $n_1 := \lfloor n/2 \rfloor$, $n_2 := n - n_1$, and $T_2 := T - n_1$. When $(\kappa_j)_{j=1}^d$ are known with $\kappa_j > 0$, define
\begin{align}
  \hat a_j &:= \frac{1}{n_1 \kappa_j} \sum_{i=1}^{n_1} \Bigl(\1\{C_{Bi}\!=\!O_j\} Y_{Bi} - \1\{C_{Ai}\!=\!O_j\} Y_{Ai}\Bigr), \\
  \hat\mu &:= \frac{1}{n_2(1\!-\!\kappa\!-\!t)} \sum_{i=n_1+1}^n \1\{C_{Ai}\!=\!\Lreg\} Y_{Ai}, \\
  \hat b &:= \frac{1}{t T_2} \sum_{i=n_1+1}^T \1\{C_{Bi}\!=\!\Lreg\} V_i.
\end{align}
Set $\kmin := \min_{j\in[d]} \kappa_j$, $\Skappa := \sum_{j=1}^d \kappa_j^{-1}$, $D := A^2 B^2$, and $U_{\ind} := \frac{B^2}{n\kmin} + \frac{A^2}{T} + \frac{\Skappa}{nT}$. The gated estimator \texttt{SS-Gate} ($\hat\beta$) sets $\hat q_{\br} := 0$ whenever $\kmin = 0$, $AB = 0$, or $U_{\ind} > D$, and $\hat q_{\br} := \clip(\hat a^\top \hat b, -AB, AB)$ otherwise, returning $\hat\beta := \hat\mu + \frac{t}{2H_0}\hat q_{\br}$.

\begin{lemma}
\label{lem:moments}
Under $\Mexact$ with $\kmin > 0$, $\hat a$, $\hat b$, and $\hat\mu$ are unbiased and mutually independent. Writing $\Sigma_a := \Cov(\hat a)$ and $\Sigma_b := \Cov(\hat b)$, the unclipped estimator $\tilde\beta := \hat\mu + \frac{t}{2H_0}\hat a^\top \hat b$ satisfies
\begin{multline}
  \E\bigl[\mathcal{E}(f_{\tilde\beta})\bigr]
  = H_0 \Var(\hat\mu) \\
  + \frac{t^2}{4H_0}\Bigl(b^\top \Sigma_a b + a^\top \Sigma_b a + \tr(\Sigma_a \Sigma_b)\Bigr),
\end{multline}
where $\Sigma_a, \Sigma_b$ have closed-form entries (Appendix~\ref{app:moments}) and satisfy $\Sigma_a \preceq \frac{C}{n}\diag(\kappa_1^{-1},\dots,\kappa_d^{-1})$ and $\Sigma_b \preceq \frac{C}{T} I_d$.
\end{lemma}

Because $O_1,\dots,O_d$ are disjoint, each single-sample vector in $\hat a$ has at most one nonzero coordinate. Thus $\Sigma_a$ carries nonzero off-diagonal entries proportional to $(\nu_j+a_j)(\nu_k+a_k) + \nu_j\nu_k$ whenever this factor is nonzero, yet its uncentered second-moment matrix is strictly diagonal and controls $\Sigma_a$ in the Loewner order.

\begin{table*}[t]
  \centering
  \caption{Exact-model excess prediction risk ($\times 10^5$, MCSE in parentheses; $M=3{,}000$ replicates).}
  \label{tab:exact}
  \scriptsize
  \setlength{\tabcolsep}{0pt}
  \renewcommand{\arraystretch}{0.80}
  \begin{tabular*}{\textwidth}{@{\extracolsep{\fill}}lrrrrrr@{}}
    \toprule
    Scenario ($A, B$) & $N$ & SS-Gate & Zero & Cell & Raw & PL \\
    \midrule
    Coupling ($d=600, n=200\text{k}, \kappa=.2$; $1, .035$)       & $0$  & $2.77\ (0.08)$  & $3.73\ (0.08)$   & $2.77\ (0.08)$  & $4.55\ (0.11)$  & $1.71\ (0.05)$ \\
    Coupling ($d=600, n=200\text{k}, \kappa=.2$; $1, .035$)       & $4n$ & $1.64\ (0.04)$  & $3.73\ (0.08)$   & $1.65\ (0.04)$  & $1.89\ (0.05)$  & $0.58\ (0.02)$ \\
    Unit-norm ($d=600, n=200\text{k}, V/\sqrt{d}$; $1, .035$)     & $0$  & $1.50\ (0.04)$  & $1.50\ (0.04)$   & $1.50\ (0.04)$  & $1.50\ (0.04)$  & $0.36\ (0.01)$ \\
    Unit-norm ($d=600, n=200\text{k}, V/\sqrt{d}$; $1, .035$)     & $4n$ & $1.49\ (0.04)$  & $1.50\ (0.04)$   & $1.49\ (0.04)$  & $1.49\ (0.04)$  & $0.36\ (0.01)$ \\
    Weak uniform ($d=16, n=10\text{k}, \kappa=.1$; $1, .25$)      & $0$  & $36.37\ (0.94)$ & $138.41\ (2.19)$ & $33.98\ (0.88)$ & $42.97\ (1.09)$ & $13.78\ (0.41)$ \\
    Non-uniform gated ($d=16, n=10\text{k}, p^2$; $1, .25$)       & $0$  & $28.93\ (0.74)$ & $28.93\ (0.74)$  & $57.07\ (1.40)$ & $119.57\ (4.38)$ & $6.81\ (0.18)$ \\
    Zero-overlap id.\ ($d=16, n=200\text{k}, \kappa_1\!=\!b_1\!=\!0$; $1, .25$) & $0$ & $55.28\ (0.33)$ & $55.28\ (0.33)$ & $1.81\ (0.05)$ & $1.91\ (0.05)$ & $54.58\ (0.16)$ \\
    \bottomrule
  \end{tabular*}
  \vspace{1pt}
  \parbox{\textwidth}{\raggedright\footnotesize\textit{Note:} Mean $\E[\mathcal{E}(f_{\hat\beta})] \times 10^5$ (MCSE). \texttt{SS-Gate} uses known $\kappa_j$ (Section~\ref{sec:estimator}); \texttt{Zero} sets $\hat q_{\br}=0$; \texttt{Raw} omits clipping (zeroing $\kappa_j=0$ coordinates); \texttt{Cell} uses known-probability normalized $\hat\mu$ and known $H_0$, setting empty site-cell means to $0$ (distinct from Theorem~\ref{thm:adapt-k}'s exact \texttt{Cond} in Table~\ref{tab:app-zeroprior}); \texttt{PL} pools all base outer-region labels with \texttt{SS-Gate}'s bridge. Quadratic $p^2$ overlap and canceling orientation appear in Appendix~\ref{app:exp-exact}.}
\end{table*}

\subsection{Minimax Rate, Adaptation, and Corollaries}
\label{sec:main-theorem}

\begin{theorem}[Minimax excess risk]
\label{thm:minimax}
Under Model $\Mexact$, let $D := A^2 B^2$, $\kmin := \min_{j\in[d]} \kappa_j$, $\Skappa := \sum_{j=1}^d \kappa_j^{-1}$, and $T := n + N$. There exist absolute constants $0 < c < C < \infty$, uniform over all $n \ge 2$, $N \ge 0$, $d \ge 1$, $A \in [0,1]$, $B \in [0,1/2]$, and all valid $(\kappa_j)_{j=1}^d$ with $\sum_{j=1}^d \kappa_j \le 1/4$, such that over all measurable estimators $\hat\beta$,
\begin{multline}
  \Rstar := \inf_{\hat\beta} \sup_{\mu,\nu,h,a,b} \E\bigl[\mathcal{E}(f_{\hat\beta})\bigr] \\
  \;\asymp\; \frac{1}{n} + \min\!\left\{D,\; \frac{B^2}{n\kmin} + \frac{A^2}{T} + \frac{\Skappa}{nT}\right\},
\end{multline}
with the bridge term equal to $D$ if $\kmin = 0$ and $0$ if $AB = 0$. The upper bound is attained by \texttt{SS-Gate}.
\end{theorem}

Here $1/n$ reflects estimating $\mu$; inside the minimum, $x := B^2/(n\kmin)$ is bridging on the weakest band, $y := A^2/T$ is target sensitivity, and $z := \Skappa/(nT)$ is bilinear coupling. If $x+y+z>D$, zero bridging is optimal.

Attaining this rate requires neither $(\kappa_j)_{j=1}^d$ nor $H_0$ nor gating. From counts $M_{Aj}, M_{Bj}$ (Half~1) and $M_{A\Lreg}$ (Half~2), set $\hat a_{\emp,j} := \bar Y_{Bj}-\bar Y_{Aj}$ if $M_{Aj},M_{Bj}\ge 1$ ($0$ else), $\hat\mu_{\emp} := \bar Y_{A\Lreg}$ if $M_{A\Lreg}\ge 1$ ($0$ else), and $\hat H_0 := \clip\bigl(\frac{1}{2n_1}\sum_{i=1}^{n_1}(\1\{C_{Ai}\in\Lreg\cup\Rreg\}+\1\{C_{Bi}\in\Lreg\cup\Rreg\}),\, 3/4,\, 1\bigr)$.

\begin{theorem}[Instance-adaptive estimation]
\label{thm:adapt-k}
Under Model $\Mexact$ with unknown $(\kappa_j)_{j=1}^d$ and $H_0$, let $I_+ := \{j \in [d] : \kappa_j > 0\}$, $I_0 := [d] \setminus I_+$, and $\Skappa^+ := \sum_{j \in I_+} \kappa_j^{-1}$ (empty sums equal $0$). Uniformly over all parameter ranges in Theorem~\ref{thm:minimax}, an absolute constant $C < \infty$ exists such that $\hat\beta_{\emp} := \hat\mu_{\emp} + \frac{t}{2\hat H_0}\clip(\hat a_{\emp}^\top \hat b, -AB, AB)$ obeys:
\emph{(a) Pointwise active-support bound:} for every $(\mu,\nu,h,a,b)$,
\begin{multline}
  \E\bigl[\mathcal{E}(f_{\hat\beta_{\emp}})\bigr] \;\le\; C\Biggl[\frac{1}{n} + \min\Biggl\{D,\; (a_{I_0}^\top b_{I_0})^2 \\
  + \frac{1}{n}\sum_{j\in I_+}\frac{b_j^2}{\kappa_j} + \frac{\|a_{I_+}\|_2^2}{T} + \frac{\Skappa^+}{nT}\Biggr\}\Biggr].
\end{multline}
\emph{(b) Uniform minimax adaptation:} taking the supremum over $(\mu,\nu,h,a,b)$ recovers the exact upper bound of Theorem~\ref{thm:minimax} for all $(\kappa_j)_{j=1}^d$ (including $\kmin = 0$) with zero logarithmic penalty; whenever $a_{I_0}^\top b_{I_0} = 0$, $\hat\beta_{\emp}$ attains the active-support rate without conservative $O(D)$ gating.
\end{theorem}

Here $a_{I_0}^\top b_{I_0} = 0$ removes omission bias at that parameter point; class-wide point identification of $\beta^*$ (for $\|a_{I_+}\|_2 < A$) requires $b_{I_0} = 0$, since the sharp identified interval has half-width $\frac{t}{2H_0}\|b_{I_0}\|_2\sqrt{A^2 - \|a_{I_+}\|_2^2}$ (Appendix~\ref{app:adapt-k}).

For the remaining radii $(A,B)$, set $K := 2\lceil 26\log n\rceil + 1$ and, if $n_1\ge K$, split Half~1 into $K$ blocks of size $m_1:=\lfloor n_1/K\rfloor$ per site (excluding the remainder $n_1 - K m_1$ from blocks while retaining it in $\hat H_0$). Pairing the first $M_j^{(k)}:=\min(M_{Aj}^{(k)},M_{Bj}^{(k)})$ arrivals per (block, band), let $\hat a_{\mathrm{pair},j}^{(k)}:=\frac{1}{M_j^{(k)}}\sum_{i=1}^{M_j^{(k)}}(Y_{Bi}^{(k,j)}-Y_{Ai}^{(k,j)})$ if $M_j^{(k)}\ge 1$ ($0$ else). Reusing the unsplit $\hat b$ from Half~2, form $\hat q^{(k)}:=(\hat a_{\mathrm{pair}}^{(k)})^\top\hat b$ with order statistics $\hat q_{\mathrm{lo}}:=\hat q_{(r+1)}$, $\hat q_{\med}:=\hat q_{((K+1)/2)}$, $\hat q_{\mathrm{hi}}:=\hat q_{(K-r)}$ ($r:=\lfloor 0.10K\rfloor$), set $\hat q_{\mathrm{adapt}}:=\clip(\hat q_{\med}\1\{\hat q_{\mathrm{lo}}>0\text{ or }\hat q_{\mathrm{hi}}<0\},-\tfrac12,\tfrac12)$ ($0$ if $n_1<K$; zero/empty blocks cast no vote), and return $\hat\beta_{\mathrm{full}}:=\hat\mu_{\emp}+\frac{t}{2\hat H_0}\hat q_{\mathrm{adapt}}$ (no $(\kappa_j), H_0, A, B$ needed). Let $\Theta(A',B')$ restrict $\Mexact$ to $\|a\|_2\le A'$, $\|b\|_2\le B'$.

\begin{theorem}[Full adaptation and logarithmic barrier]
\label{thm:adapt-ab}
Under $\Mexact$ (known partition, $t$, Gaussian noise law, and global bounds $A \le 1, B \le 1/2$) with unknown $(\kappa_j)_{j=1}^d$, $H_0$, and $(A,B)$, an absolute constant $C < \infty$ exists (uniform over Theorem~\ref{thm:minimax}) such that:
\emph{(a) Zero-prior upper bound:} for every $(\mu,\nu,h,a,b)$,
\begin{multline}
  \E\bigl[\mathcal{E}(f_{\hat\beta_{\mathrm{full}}})\bigr] \le C\Bigl[\frac{1}{n} + \min\Bigl\{D,\; (a_{I_0}^\top b_{I_0})^2 \\
  + \frac{\log(en)}{n}\sum_{j\in I_+}\frac{b_j^2}{\kappa_j} + \frac{A^2}{T} + \frac{\Skappa^+\log(en)}{nT}\Bigr\}\Bigr].
\end{multline}
\emph{(b) Matching logarithmic lower bounds:} Fix $M \ge 1$ and known $(\kappa_j)_{j=1}^d$ with $\kmin > 0$; each bound applies to the same estimator $\hat\beta$ satisfying the small-ball budget.
\emph{(i)} If $B_1 \in (0,1/2]$ satisfies $L_x := \log\bigl(\frac{t^2 B_1^2}{32 H_0 M \kmin}\bigr) \ge 1$ and $A_1 := \sqrt{L_x/(2n\kmin)} \le 1$, then $\sup_{\Theta(0,B_1)}\E[\mathcal{E}(f_{\hat\beta})] \le M/n$ implies $\sup_{\Theta(A_1,B_1)}\E[\mathcal{E}(f_{\hat\beta})] \ge \frac{t^2}{32 H_0}\frac{B_1^2}{n\kmin}L_x$.
\emph{(ii)} Under uniform $\kappa_j = \kappa/d$ with $n\kappa/d \ge 6\log(nd)$, if $\tilde L := \frac{1}{2}\log\bigl(\frac{t^2\Skappa}{64 H_0 M T}\bigr) \ge 1$ and $\tau := \sqrt{\tilde L\Skappa/(nT)}$ satisfies $A_1 := (\tau\sqrt{tdT/(n\kappa)})^{1/2} \le 1$ and $B_1 := (\tau\sqrt{n\kappa/(tdT)})^{1/2} \le 1/2$, then $\sup_{\Theta(0,0)}\E[\mathcal{E}(f_{\hat\beta})] \le M/n$ implies $\sup_{\Theta(A_1,B_1)}\E[\mathcal{E}(f_{\hat\beta})] \ge \frac{t^2}{16 H_0}\frac{\Skappa}{nT}\tilde L$.
\end{theorem}

Theorem~\ref{thm:adapt-ab} separates free adaptation to $(\kappa_j)$ (Theorem~\ref{thm:adapt-k}) from the tight $\Theta(\log n)$ constrained-risk price of unknown $(A,B)$ along separate hard sequences for each channel (fixed $B_1\in(0,1/2]$, $\kmin\asymp n^{-\gamma}$ for fixed $\gamma\in(0,1)$, $T\ge n$ in~(i); $T=n,\kappa=1/4,d\asymp n^\xi$ for fixed $\xi\in(1/2,2/3)$ in~(ii)), with no extra $\log d$ penalty.

\begin{table*}[t]
  \centering
  \caption{Out-of-model and real-data test excess MSE ($\times 10^4$; MCSE in parentheses).}
  \label{tab:real}
  {\fontsize{6.8pt}{8.1pt}\selectfont
  \setlength{\tabcolsep}{0pt}
  \renewcommand{\arraystretch}{0.96}
  \begin{tabular*}{\textwidth}{@{\extracolsep{\fill}}lrrrrrrrrr@{}}
    \toprule
    Dataset / Regime & $d$ & Open & Plug-in & Pool & Clip & Shared & Sep & Fed-Dist. & Oracle \\
    \midrule
    Nonlinear SZ (ctrl.) & $8$  & --- & $11.95\,(1.90)$ & $45.17\,(4.44)$ & --- & $7.62\,(1.19)$ & $8828.0\,(44.8)$ & $524.34\,(8.67)$ & $2.99\,(0.37)^\dagger$ \\
    \midrule
    ACS sim.\ (2k,2k)    & $8$  & $30$ & $0.18\,(0.05)$ & $1.01\,(0.12)$ & $0.18\,(0.05)$ & $0.88\,(0.13)$ & $0.10\,(0.02)$ & $0.10\,(0.02)$ & $0.09\,(0.02)$ \\
    ACS sim.\ (2k,2k)    & $14$ & $0$  & $0.92\,(0.13)$ & $0.92\,(0.13)$ & $0.24\,(0.06)$ & $0.87\,(0.13)$ & $0.17\,(0.03)$ & $0.19\,(0.04)$ & $0.13\,(0.03)$ \\
    ACS real (2k,2k)     & $8$  & $30$ & $0.57\,(0.14)$ & $0.44\,(0.09)$ & $0.57\,(0.14)$ & $0.39\,(0.09)$ & $0.21\,(0.06)$ & $0.18\,(0.05)$ & $0.16\,(0.05)$ \\
    \midrule
    PM sim.\ (300,200)   & $4$  & $0$  & $2.51\,(0.46)$ & $2.51\,(0.46)$ & $3.72\,(0.76)$ & $0.92\,(0.19)$ & $11.85\,(0.90)$ & $4.83\,(0.63)$ & $1.35\,(0.25)$ \\
    PM sim.\ (300,200)   & $8$  & $0$  & $9.26\,(1.01)$ & $9.26\,(1.01)$ & $10.50\,(1.19)$ & $4.22\,(0.65)$ & $0.81\,(0.23)$ & $1.10\,(0.19)$ & $2.01\,(0.34)$ \\
    PM real (300,200)    & $8$  & $0$  & $544.64\,(28.03)$ & $544.64\,(28.03)$ & $566.61\,(28.51)$ & $319.49\,(14.57)$ & $98.98\,(8.04)$ & $147.25\,(12.18)$ & $73.83\,(4.80)$ \\
    \bottomrule
  \end{tabular*}}
  \vspace{1pt}
  \parbox{\textwidth}{\raggedright\footnotesize\textit{Note:} Nonlinear SZ ($M=100$): \texttt{Pool} is the equal-weight outer-region mean (\texttt{Zero}); $^\dagger$matched nonlinear \texttt{Oracle} ($\lambda_{\mathrm{reg}}=0.1$). ACS/PM (WILDS PovertyMap metadata; $M=30$ training-mask replicates on fixed test pools, $\pi_0=0.8$, mult.\ $1.0$, $\pi_A|_{\Rreg}=\pi_B|_{\Lreg}=0$): \texttt{Open} counts gate activations; \texttt{Pool} pools labeled outer-region rows; \texttt{Clip} forces bridging; \texttt{Oracle} fits a $3d+4$-param.\ quadratic ridge ($\lambda_{\mathrm{reg}}=1$; Appendix~\ref{app:exp-real}).}
\end{table*}

\begin{corollary}
\label{cor:uniform}
\emph{(a)} If $\kappa_j = \kappa/d$ for all $j \in [d]$ ($\kappa > 0$), then $\kmin = \kappa/d$ and $\Skappa = d^2/\kappa$, giving $\Rstar \asymp \frac{1}{n} + \min\{A^2 B^2,\, \frac{d B^2}{n\kappa} + \frac{A^2}{T} + \frac{d^2}{\kappa n T}\}$.
\emph{(b)} For any fixed total overlap $\kappa = \sum_{j=1}^d \kappa_j \in (0, 1/4]$, $\kmin \le \kappa/d$ and $\Skappa \ge d^2/\kappa$, with simultaneous equality iff $\kappa_j = \kappa/d$ for all $j$; uniform allocation thus minimizes the minimax rate up to absolute constants (up to rate-level ties under truncation).
\end{corollary}

\begin{remark}
\label{rem:zero}
In the known-$b$ ridge risk $\sum_{j=1}^d b_j^2/(f_j + A^{-2})$ with $f_j \asymp n\kappa_j$, maximizing over $\|b\|_2 \le B$ gives $B^2/(\min_j f_j + A^{-2}) \to A^2 B^2 = D$ as $\min_j f_j \to 0$ (e.g., $\kmin \to 0$ at fixed $n$), echoing both the truncation cap in Theorem~\ref{thm:minimax} and (when $\alpha_0 = 0$, up to the factor $t^2/(4H_0)$) Proposition~\ref{prop:ident}(c).
\end{remark}

\begin{corollary}
\label{cor:regime}
\begin{enumerate}
  \item[(a)] \emph{Resource transition:} Set $A = 1$, $d \asymp n^{0.7}$, $\kappa_j = \kappa/d$ with $\kappa \asymp n^{-0.1}/4$, and $B^2 \asymp n^{-0.35}/4$. At $N = 0$, $z \asymp n^{-0.5}$ dominates $1/n$, $x \asymp n^{-0.55}$, and $y = n^{-1}$ while staying below $D \asymp n^{-0.35}$. Increasing $N \asymp n^{1.2}$ drops $z \asymp n^{-0.7}$ below $x \asymp n^{-0.55}$, shifting the bottleneck to labeled bridging.
  \item[(b)] \emph{Fixed-$d$ and unit-norm boundaries:} For fixed $d$, $\kmin > 0$, and $AB > 0$, $z \le d/(Tn\kmin) = dxy/D$ precludes independent dominance of $z$. If $\psi$ on $\Lreg \cup \Rreg$ is rescaled to unit norm $V/\sqrt{d}$ (adjusting $g|_{\Rreg}$), all bridge terms divide by $d$. For \emph{any} (possibly non-uniform) $(\kappa_j)$ with $\kmin > 0$, $A \le 1$, and $T \ge n$, setting $s_{\mathrm{avg}}^2 := \frac{\Skappa}{dn} \le \frac{1}{n\kmin} =: s_{\max}^2$, either $s_{\max}^2 \le A^2$ ($z_{\mathrm{norm}} = s_{\mathrm{avg}}^2/T \le 1/n$) or $s_{\max}^2 > A^2$ ($x_{\mathrm{norm}} \ge D_{\mathrm{norm}}$), ruling out isolated coupling dominance.
  \item[(c)] \emph{Uniform energy and density ratio:} Both $\E_w[Y^2]$ and $\E_{P_L}[\rho^2(X)]$ are bounded by an absolute constant uniformly in $d$, $(\kappa_j)$, $A$, and $B$.
\end{enumerate}
\end{corollary}

Corollary~\ref{cor:regime}(c) keeps response energy and $\E_{P_L}[\rho^2]$ uniformly $O(1)$, while~(b) shows that rescaling $\psi|_{\Lreg}$ from $V$ to $V/\sqrt{d}$ collapses the coupling regime behind $1/n$ or $D_{\mathrm{norm}}$.

\section{Proof Overview}
\label{sec:proof-arch}

For Theorem~\ref{thm:minimax} (Appendix~\ref{app:thm-minimax}), sample splitting decouples $\hat a-a$, $\hat b-b$, and $\hat\mu-\mu$, isolating $b^\top\Sigma_a b$, $a^\top\Sigma_b a$, and $\tr(\Sigma_a\Sigma_b)$; clipping contracts onto $[-AB,AB]$ and gating caps error at $D$. The lower bounds use full unsplitted data: two-point KL arguments yield $c/n$, $c\min\{D,B^2/(n\kmin)\}$ (collapsing to $\KL=0$ when $\kappa_{j^*}=0$), and $c\min\{D,A^2/T\}$. For the coupling term ($\kmin>0$), set $c_1=1/8$, $\tau:=c_1\min\{AB,\sqrt{\Skappa/(nT)}\}$, $\delta_j:=\tau\kappa_j^{-1}/\Skappa$, $u_j:=\sqrt{(A/B)\delta_j}$, and $v_j:=\sqrt{(B/A)\delta_j}$ (minimizing $\sum_j\kappa_j\delta_j^2=\tau^2/\Skappa$ under $\sum_j\delta_j=\tau$). Comparing correlated-sign priors $\pi_\pm$: $(a_j,b_j)=(u_j S_j,\pm v_j S_j)$ ($a^\top b=\pm\tau$) against $\pi_0$: $(u_j S_j,v_j S_j')$ conditioned on the ancillary $\sigma$-algebra $\mathcal{F}$ of region indicators and $(U,|W|)$ decouples all $d$ coordinates with exact likelihood ratios $1\pm t_j h_j$ (posterior sign means). Pinsker's inequality gives $\E_0[t_j^2\mid\mathcal{F}]\le\min(1,m_j u_j^2)$ and $\E_0[h_j^2\mid\mathcal{F}]\le\min(1,2lv_j^2)$ without requiring $m_j\perp l$. Subadditivity of $\Hel^2$ yields $\Hel^2(P_\pm,P_0)\le 2\sum_j\delta_j^2\E[m_jl]\le 2nT\tau^2/\Skappa\le 1/32$, so $\TV(P_+,P_-)\le 2^{-3/2}<1/2$ and $\Rstar\ge\frac{t^2}{16}\tau^2$. This adapts the bilinear variance and correlated-sign mixture templates of \citet{robins2009minimax,collier2017minimax,singh2018inner}; our distinct elements are site-level structural zeros, sparse random counts $(m_j,l)$, uneven $(\kappa_j)$ separating $\kmin$ from $\Skappa$, and the constrained-risk radius barrier below.

For Theorem~\ref{thm:adapt-k} (Appendix~\ref{app:adapt-k}), $\E[\1\{M\ge 1\}/M]\le\frac{2}{(m+1)p}$ and zero-cross-term decomposition via $a_E=(a_j\1_{E_j})$ isolate $I_+$. For Theorem~\ref{thm:adapt-ab} (Appendix~\ref{app:adapt-ab}), conditioning on unsplit $\hat b$ makes the $K\asymp\log(en)$ paired-difference blocks i.i.d.\ with symmetric noise; Gaussian smoothing from $\varepsilon\sim\mathcal{N}(0,1)$ turns the sign gate into an automatic $O(AB+r(\hat b))$ cap and Fubini/Jensen absorbs $\E[r(\hat b)^2]\lesssim 1/n$. Lower bounds apply the constrained risk inequality \citep{brown1996constrained} to a two-point $O_{j^*}$ shift and a correlated-sign mixture truncated onto a high-probability count event.

\begin{figure*}[t]
  \centering
  \begin{subfigure}[t]{0.38\textwidth}
    \centering
    \includegraphics[width=\textwidth]{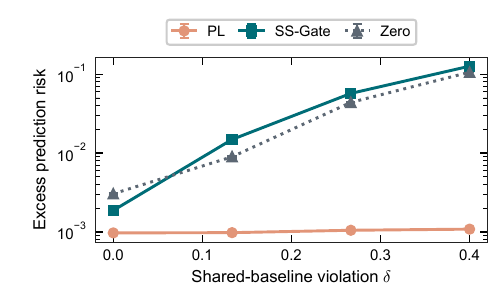}
    \caption{Shared-baseline violation $\delta$.}
    \label{fig:misspec}
  \end{subfigure}\hspace{0.04\textwidth}%
  \begin{subfigure}[t]{0.38\textwidth}
    \centering
    \includegraphics[width=\textwidth]{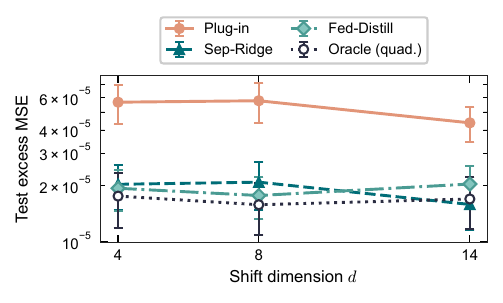}
    \caption{ACS CA/NY real response.}
    \label{fig:acs}
  \end{subfigure}
  \vspace{2pt}
  \caption{Out-of-model excess prediction risk ($\pm 1$ MCSE). (a) Shared-baseline violation $\delta \in [0, 0.4]$ ($n=2\text{k}, N=4\text{k}, d=8$; \texttt{PL} uses Half-2 outer-region pooling). (b) ACS CA/NY real-response test excess MSE across PCA shift dimension $d \in \{4,8,14\}$.}
  \label{fig:stress-acs}
\end{figure*}

\section{Experiments}
\label{sec:experiments}

We evaluate Theorems~\ref{thm:minimax}--\ref{thm:adapt-ab}, stress-test six perturbations, and examine the theoretical operating boundaries on a nonlinear structural-zero positive control, ACS CA/NY, WILDS PovertyMap, and Beijing air quality \citep{zhang2017beijing} ($\pm 1$ MCSE reported; descriptive dispersion for $t_3$ in Table~\ref{tab:app-stress}).

\subsection{Exact-Model Simulations}
\label{sec:exp-exact}

Across $149$ positive-overlap scaling and $27$ phase-diagram configurations ($M = 3{,}000$ replicates each; plus $27$ zero-overlap designs), empirical unclipped risks agree with Lemma~\ref{lem:moments} within expected sampling error (Appendix~\ref{app:exp-exact}). Figure~\ref{fig:phase} plots the exact analytic phase boundaries as $N$ grows from $0$ to $16n$. Under uniform overlap ($d=8, A=1, B=0.25$), the four-point log-slope against $n$ flattens monotonically from $-1.028$ ($\kappa=0.2$) to $-0.628$ ($\kappa=0$), tracking truncation. Holding $\kmin = 0.001$ fixed while raising $\Skappa$ from $1{,}495$ to $7{,}011$ raises \texttt{SS-Gate} risk by $+3.03\pm 1.00\times 10^{-6}$ ($5{,}000$ paired replicates; Appendix~\ref{app:exp-exact}), directly separating $\Skappa$ from $\kmin$.

Table~\ref{tab:exact} compares \texttt{SS-Gate} with \texttt{Zero}, \texttt{Cell}, \texttt{Raw}, and \texttt{PL}. Under coupling ($d=600, n=200\text{k}, \kappa=0.2, A=1, B=0.035$), raising $N$ from $0$ to $4n$ lowers $z$ from $4.5$ to $0.9\times 10^{-5}$ at fixed $x = 1.84\times 10^{-5}$, cutting \texttt{SS-Gate} from $2.77$ to $1.64\times 10^{-5}$ (paired $-1.12\pm 0.06\times 10^{-5}$) and \texttt{PL} from $1.71$ to $0.58\times 10^{-5}$; clipping cuts $N=0$ risk from $4.55$ (\texttt{Raw}) to $2.77\times 10^{-5}$. Under unit-norm $V/\sqrt{d}$, bridge risk drops to $2.23\times 10^{-8}$ and total risk matches $O(1/n)$ ($1.50\times 10^{-5}=3/n$; Corollary~\ref{cor:regime}(b)).

Non-uniform overlap shows both sides of gating. On quadratic overlap ($d=16, n=10\text{k}, \kappa=0.1, A=1, B=0.25$, canceling orientation), \texttt{SS-Gate} halves risk vs.\ \texttt{Cell} ($28.93$ vs.\ $57.07\times 10^{-5}$) and beats \texttt{Raw} by $4.1\times$. Under point-identified zero overlap ($d=16, n=200\text{k}, \kappa_1=b_1=0$), $\kmin=0$ gates \texttt{SS-Gate}/\texttt{PL} ($55.28, 54.58\times 10^{-5}$), while \texttt{Cell} reaches $1.81\times 10^{-5}$. On shared draws ($M=1{,}000$; Table~\ref{tab:app-zeroprior}), Theorem~\ref{thm:adapt-ab}'s exact \texttt{Full} ($K=517,553$) stays closed ($0/1{,}000$; $\le 4.72\times 10^{-18}$ on row~4), matching \texttt{Zero}; practical $K=21$ \texttt{K21} has $0/1{,}000$ opens on Null/Tiny, beats \texttt{Cond} under cancellation ($4.12$ vs.\ $5.20\times 10^{-4}$; paired $-1.08\pm 0.21$, vs.\ \texttt{Zero}: $+1.79\pm 0.13\times 10^{-4}$), and reaches $1.23$ vs.\ $11.45\times 10^{-4}$ (\texttt{Zero}) under $\kappa_1=b_1=0$ ($9.3\times$; vs.\ \texttt{Cond}: $+0.07\pm 0.02\times 10^{-4}$).

\subsection{Stress Suite and Real Data}
\label{sec:exp-real}

Perturbing six assumptions across four severity levels ($M = 2{,}000$; Appendix~\ref{app:exp-stress}), both \texttt{SS-Gate} and Half-2 pooled \texttt{PL} remain stable and beat \texttt{Zero} across the five shared-baseline perturbations: unknown $\kappa_j$, random MAR, heteroscedastic errors, heavy-tailed $t_5$ noise ($1.89$ and $0.95$ vs.\ $3.03\times 10^{-3}$; $t_3$ has infinite squared-loss variance and is reported descriptively in Table~\ref{tab:app-stress}), and correlated $W$. Under opposite baseline shifts $\delta \in [0, 0.4]$ (Figure~\ref{fig:misspec}), \texttt{SS-Gate} climbs to $0.1266\pm 0.00077$ while \texttt{PL} stays at $0.00109\pm 0.000035$ via symmetric cancellation.

Table~\ref{tab:real} evaluates the operating boundaries via same-baseline ablations (Appendix~\ref{app:exp-real}). On the nonlinear positive control ($d=8$, $\pi_A|_{\Rreg}=\pi_B|_{\Lreg}=0$, $M=100$), \texttt{Plug-in} cuts \texttt{Pool} by $3.8\times$ (paired $-33.22\pm 3.03\times 10^{-4}$), beating \texttt{Fed-Distill} ($44\times$) and \texttt{Sep-Ridge} ($739\times$), while centralized \texttt{Shared-Ridge} reaches $7.62\times 10^{-4}$ (paired $-4.33\pm 1.98\times 10^{-4}$).

On ACS CA/NY (age-partitioned) and WILDS PovertyMap metadata (Malawi/Kenya, nightlight-partitioned; $M=30$ replicates on fixed test pools, $\pi_0=0.8$), screening residual gaps are $0.00349$ and $-0.00426$, while $d=8$ working diagnostics diverge sharply (AUC $0.598$ vs.\ $1.000$, effective rank $5.98$ vs.\ $2.13$, $\lambda_{\min}$ $2.3\times 10^{-3}$ vs.\ $4.7\times 10^{-8}$; Table~\ref{tab:app-dev}). Same-baseline ablation isolates bridging: on ACS semi-synthetic ($d=8$, open $30/30$), bridging cuts \texttt{Pool} from $1.01$ to $0.18\times 10^{-4}$ (paired $-0.83\pm 0.10\times 10^{-4}$, $5.6\times$; $d=4$: $2.74\to 0.18\times 10^{-4}$, $15\times$), whereas at $d=14$ the gate closes ($0/30$), missing forced \texttt{Clip}'s gain ($0.24$ vs.\ $0.92\times 10^{-4}$, paired $-0.68\pm 0.08\times 10^{-4}$). On PovertyMap, the gate stays closed ($0/840$): at $d=4$ semi-synthetic, \texttt{Plug-in} equals \texttt{Pool} ($2.51\times 10^{-4}$), avoiding forced \texttt{Clip}'s loss ($3.72\times 10^{-4}$, paired $+1.21\pm 0.43\times 10^{-4}$) while beating \texttt{Sep-Ridge} ($11.85$) and \texttt{Fed-Distill} ($4.83$). On real ACS (Figure~\ref{fig:acs}; $d=8$ open $30/30$, \texttt{Plug-in}$-$\texttt{Pool}: $+0.14\pm 0.06\times 10^{-4}$) and PovertyMap, \texttt{Sep-Ridge} and \texttt{Fed-Distill} dominate (\texttt{ACS $d=8$} paired vs.\ \texttt{Plug-in}: $-0.37\pm 0.15$, $-0.40\pm 0.13\times 10^{-4}$).

\section{Discussion}
\label{sec:discussion}

Our results establish the fundamental limits, adaptation costs, and operating boundaries of multi-site learning under complementary coverage. Theorem~\ref{thm:minimax} separates $\kmin$ from $\Skappa$, showing how unlabeled data compress bilinear coupling $\Skappa/(nT)$ until labeled bridging $B^2/(n\kmin)$ dominates. Theorems~\ref{thm:adapt-k} and~\ref{thm:adapt-ab} draw a clear line between nuisance estimation and signal calibration: estimating $(\kappa_j)$ and $H_0$ is statistically free and preserves active-support rates, whereas unknown radii $(A,B)$ carry a tight $\Theta(\log n)$ constrained-risk price on both channels with no extra $\log d$ factor.

Empirically, same-baseline bridging excels under shared nonlinear extrapolation (positive control) and ACS semi-synthetic settings ($d=4,8$), conservative gating falls back to \texttt{Pool} under severe mismatch (avoiding forced-bridge degradation on PovertyMap, $d=4$), and site-local ridge or distillation dominate on real heterogeneous responses, while Corollary~\ref{cor:regime}(b) rules out isolated coupling dominance under unit-norm PCA scaling. Extending this theory beyond scalar predictors, two sites, and Gaussian errors (to vector predictors, $K$-site overlap graphs, non-Gaussian noise, nonparametric shifts, and local baseline misspecification) remains open.

\newpage
\section*{Impact Statement}
This work develops theoretical foundations and minimax risk bounds for multi-site semi-supervised prediction under complementary label coverage. By clarifying when cross-site outcome bridging succeeds and when site-local estimation is preferable under structural missingness or model misspecification, the results support more reliable statistical deployment across heterogeneous clinical and survey registries, while noting that unverified cross-site bridging under baseline mismatch can degrade accuracy, motivating the conservative gating and diagnostic checks studied here.

\bibliography{references}
\bibliographystyle{icml2027}

\newpage
\appendix
\onecolumn

\section{Proofs of Theoretical Results}
\label{app:proofs}

Throughout this appendix, we use the unified notation of Sections~\ref{sec:general} and~\ref{sec:main-theory}. Absolute constants $0 < c < C < \infty$ may change from line to line.

\subsection{Proof of Proposition~\ref{prop:ident}}
\label{app:prop-ident}

\begin{proof}
Under $P_w^X \ll P_L^X$, any $P_L^X$-null set is also $P_w^X$-null, so $l(X) = \E_L[Y \mid X]$ and $c(X) = \E_L[D_S \mid X]$ are defined $P_w^X$-almost everywhere. On site $k$'s labeled support, $m_k(X) = g(X) + D_k(X)^\top \alpha$ gives $l(X) = g(X) + c(X)^\top \alpha$ and $Y - l(X) = Z^\top \alpha + \sigma_S(X)\varepsilon$, whence
\begin{equation}
  J_L \alpha = r_L, \qquad J_L := \E_L[Z Z^\top], \quad r_L := \E_L[Z(Y - l(X))].
  \label{eq:normal-eq}
\end{equation}
For any $v \in \ker(J_L)$, $\E_L[(D_S^\top v - c(X)^\top v)^2] = v^\top J_L v = 0$, so $D_S^\top v = c(X)^\top v$ $P_L$-a.s. Thus $c_v(x) := D_k(x)^\top v$ is well-defined and independent of $k$ on the labeled support (agreeing with $c(x)^\top v$ $P_w^X$-a.e.).

Let $\Pi_{\ker} := P_{\ker(J_L)}$ and fix a data-compatible law $P_{\mathrm{obs}}$ with some $(g^*, \alpha^*) \in \Theta(P_{\mathrm{obs}})$. Writing $\alpha^* = \alpha_0 + v^*$ with $\alpha_0 := J_L^+ r_L \in \range(J_L)$ and $v^* \in \ker(J_L)$, we have $\|\alpha_0\|_2^2 + \|v^*\|_2^2 = \|\alpha^*\|_2^2 \le A^2$ (so $A_{\eff} = \sqrt{A^2 - \|\alpha_0\|_2^2} \ge 0$), and $g_0 := g^* + c_{v^*} \in \mathcal{G}$ by closure of $\mathcal{G}$, satisfying $g_0 = l - c^\top \alpha_0$ on the labeled support. For any $v \in \ker(J_L)$, the pair $(g_0 - c_v, \alpha_0 + v)$ lies in $\Theta(P_{\mathrm{obs}})$ if and only if $\|\alpha_0 + v\|_2^2 = \|\alpha_0\|_2^2 + \|v\|_2^2 \le A^2$, i.e., $\|v\|_2 \le A_{\eff}$. Substituting $g = l - c^\top \alpha$ into $q = \E_w[\varphi(X) m_S(X)]$ yields
\begin{equation}
  q = \E_w[\varphi(X) l(X)] + B_w^\top \alpha, \qquad B_w := \E_w\bigl[(D_S - c(X))\varphi(X)^\top\bigr],
  \label{eq:q-decomp}
\end{equation}
where both $\E_w[\varphi l]$ and $B_w$ are finite by $\|c(X)\|_2 \le \|\psi(X)\|_2$ (via Jensen) and finite second moments of $(Y,\varphi,\psi)$, and are identified from $(P_L, P_w^{X,S})$.

\textbf{(a) Point identification.}
By \eqref{eq:q-decomp}, $q$ takes a unique value over $\Theta(P_{\mathrm{obs}})$ iff $B_w^\top v = 0$ for every $v \in \ker(J_L)$ with $\|v\|_2 \le A_{\eff}$. When $A_{\eff} > 0$, this holds iff $B_w^\top v = 0$ for all $v \in \ker(J_L)$, i.e., $\Pi_{\ker} B_w = 0$ ($\col(B_w) \subseteq \range(J_L)$). Uniformly across all $P_{\mathrm{obs}}$ induced by $\Theta$, for $A > 0$ any $(g, 0) \in \Theta$ (with $g \in \mathcal{G} \ne \emptyset$) satisfies $A_{\eff} = A > 0$, giving the same equivalence.

\textbf{(b) Sharp partial-identification interval.}
For any $u \in \R^p$ and $\alpha = \alpha_0 + v$ ($v \in \ker(J_L)$, $\|v\|_2 \le A_{\eff}$), \eqref{eq:q-decomp} gives $u^\top q = u^\top(\E_w[\varphi l] + B_w^\top \alpha_0) + (\Pi_{\ker} B_w u)^\top v$. By Cauchy--Schwarz, $|(\Pi_{\ker} B_w u)^\top v| \le A_{\eff}\|\Pi_{\ker} B_w u\|_2$, attained sharply by $(g_0 - c_v, \alpha_0 + v) \in \Theta(P_{\mathrm{obs}})$ with $v = \pm A_{\eff}\frac{\Pi_{\ker} B_w u}{\|\Pi_{\ker} B_w u\|_2}$ (or $v = 0$ if $\Pi_{\ker} B_w u = 0$).

\textbf{(c) Fiber $\TV = 0$ minimax lower bound.}
Suppose $\Pi_{\ker} B_w \ne 0$, and let $v^* \in \ker(J_L)$ with $\|v^*\|_2 = 1$ attain $\|H_w^{-1/2} B_w^\top v^*\|_2 = \|H_w^{-1/2} B_w^\top \Pi_{\ker}\|_{\op}$. Set $\tau := A_{\eff}$ and define $\theta_\pm := (g_0 \mp \tau c_{v^*}, \alpha_0 \pm \tau v^*) \in \Theta(P_{\mathrm{obs}})$. Both induce the identical observed law $P_{\mathrm{obs}}$ ($\TV = 0$), while on the target population,
\[
  q_+ - q_- = 2\tau\,\E_w\bigl[\varphi(X)(D_S^\top v^* - c(X)^\top v^*)\bigr] = 2\tau\, B_w^\top v^*.
\]
For any measurable estimator $\delta$, the parallelogram identity under $P_{\mathrm{obs}}$ yields
\begin{align*}
  \max_{s\in\{\pm\}} \E_{P_{\mathrm{obs}}}\bigl[\|\delta - q_s\|_{H_w^{-1}}^2\bigr]
  &\ge \frac{1}{2}\E_{P_{\mathrm{obs}}}\Bigl[\|\delta - q_+\|_{H_w^{-1}}^2 + \|\delta - q_-\|_{H_w^{-1}}^2\Bigr] \\
  &\ge \frac{1}{4}\|q_+ - q_-\|_{H_w^{-1}}^2
  = A_{\eff}^2 \bigl\|H_w^{-1/2} B_w^\top \Pi_{\ker}\bigr\|_{\op}^2.
\end{align*}
Since $\mathcal{G} \ne \emptyset$, fixing any $g_0 \in \mathcal{G}$ and taking $\alpha_0 = 0$ sets $A_{\eff} = A$, yielding the global lower bound over $\Theta$.

\textbf{(d) Stability w.r.t.\ $w$ vs.\ discontinuity in $J_L$.}
For fixed $P_L$ and site covariate laws $(p_k)$, $\|\Pi_{\ker}\|_{\op} \le 1$, so for any $w, w' \in \Delta_{K-1}$ preserving coverage, finite moments, and $H_{w'} \succ 0$,
\begin{align*}
  |\Delta_{\id}(w') - \Delta_{\id}(w)|
  &= A\Bigl|\bigl\|H_{w'}^{-1/2} B_{w'}^\top \Pi_{\ker}\bigr\|_{\op} - \bigl\|H_w^{-1/2} B_w^\top \Pi_{\ker}\bigr\|_{\op}\Bigr| \\
  &\le A\bigl\|(H_{w'}^{-1/2} B_{w'}^\top - H_w^{-1/2} B_w^\top)\Pi_{\ker}\bigr\|_{\op}
  \le A\bigl\|H_{w'}^{-1/2} B_{w'}^\top - H_w^{-1/2} B_w^\top\bigr\|_{\op}.
\end{align*}
Whenever $H, H' \succeq h_* I$, the integral identity $H^{-1/2} = \frac{1}{\pi}\int_0^\infty s^{-1/2}(H+sI)^{-1}\,ds$ gives $\|H^{-1/2} - H'^{-1/2}\|_{\op} \le \frac{1}{\pi}\int_0^\infty s^{-1/2}(h_*+s)^{-2}\,ds\,\|H-H'\|_{\op} = \frac{\|H-H'\|_{\op}}{2h_*^{3/2}}$. Thus $\Delta_{\id}$ is Lipschitz on any weight set with $\inf_{w'}\lambda_{\min}(H_{w'}) > 0$. Conversely, comparing across a model family with vanishing overlap eigenvalue $J_L(\varepsilon) = \varepsilon I_d$ and fixed $A > 0$, $B_w \ne 0$, $\Delta_{\id}(w) = 0$ for every $\varepsilon > 0$ yet $\Delta_{\id}(w) = A\|H_w^{-1/2} B_w^\top\|_{\op} > 0$ at $\varepsilon = 0$.
\end{proof}

\subsection{Proof of Proposition~\ref{prop:eif-oc} and Remark~\ref{rem:oc-split}}
\label{app:prop-eif-oc}

\begin{proof}
We prove the general heteroscedastic EIF first, then specialize to homoscedasticity. Let $\omega(X,S) := \sigma_S^{-2}(X)$, $\bar\omega(X) := \E_L[\omega(X,S) \mid X]$, $c_\omega(X) := \E_L[\omega(X,S) D_S \mid X]/\bar\omega(X)$, $Z_\omega := D_S - c_\omega(X)$, $J_\omega := \E_L[\omega Z_\omega Z_\omega^\top]$, and $B_{w,\omega} := \E_w[(D_S - c_\omega(X))\varphi(X)^\top]$.

\textbf{(a) Pathwise differentiability and EIF under full rank $J_L \succ 0$.}
First note that $J_L \succ 0$ implies $J_\omega \succ 0$ (since $\omega \ge \overline{\sigma}^{-2} > 0$ and $\ker(J_\omega) = \ker(J_L) = \{0\}$), so $J_\omega^+ = J_\omega^{-1}$, $\alpha = J_L^{-1} r_L$ is uniquely identified from $P_L$, and $g(X) = l(X) - c(X)^\top \alpha$ and $m_S(X) = g(X) + D_S^\top \alpha$ are uniquely identified $P_w^{X,S}$-a.e.\ (via $P_w^X \ll P_L^X$). Since $\varphi, \psi, g \in L_\infty(P_L^X)$ and $P_w^X \ll P_L^X$, we also have $\varphi, \psi, g \in L_\infty(P_w^X)$ and hence $D_S \in L_\infty(P_L) \cap L_\infty(P_w)$ and $\varphi m_S \in L_\infty(P_w)$.

Let $\{P_t\}_{t \in (-\epsilon,\epsilon)} \in \mathcal{C}_{\mathrm{reg}}$ be a regular bounded-score DQM submodel with score
\[
  s(O) = \1\{\text{labeled}\}\bigl(s_L(X,S) + s_{Y\mid X,S}(Y\mid X,S)\bigr) + \1\{\text{target pool}\}\, s_w(X,S) + s_{\mathrm{src}}(O),
\]
where $\E_L[s_L] = 0$, $\E_L[s_{Y\mid X,S} \mid X,S] = 0$, $\E_w[s_w(X,S) \mid S] = 0$ under fixed known deployment weights $w$ (or $\E_w[s_w] = 0$ if $w$ is also unknown on an unrestricted target pool), and $s_{\mathrm{src}}$ perturbs $p_{\mathrm{lab}}$. By definition of $\mathcal{C}_{\mathrm{reg}}$, the target likelihood ratio $L_t := dP_{w,t}^{X,S}/dP_w^{X,S}$ satisfies $\sup_{|t|\le\epsilon}\|L_t\|_{L_\infty(P_w)} \le C_w < \infty$, and $\Delta_t := (m_{S,t} - m_S)/t \to \dot m_S$ in $L_2(P_w^{X,S})$ with $\dot m_S(X) = \dot g(X) + D_S^\top\dot\alpha = \E_L[\varepsilon_{\res} s_{Y\mid X,S} \mid X,S]$ $P_L$-a.s.\ (hence $P_w$-a.s.\ via $P_w^X \ll P_L^X$). Decompose
\[
  \frac{q(P_t) - q(P_0)}{t}
  = \frac{\E_{w,t}[\varphi m_S] - \E_w[\varphi m_S]}{t} + \E_w[\varphi \Delta_t] + \int \varphi \Delta_t (L_t - 1)\,dP_w.
\]
The first term converges to $\E_w[\varphi m_S s_w] = \E_w[(\varphi m_S - \E_w[\varphi m_S \mid S])s_w]$ because $\varphi m_S \in L_\infty(P_w)$ and DQM implies $\int |L_t - 1 - ts_w|\,dP_w = o(|t|)$ (with $\E_w[\E_w[\varphi m_S\mid S]s_w]=0$, or $q$ replacing $\E_w[\varphi m_S\mid S]$ when $w$ is free). The second term converges to $\E_w[\varphi \dot m_S]$ since $\varphi \in L_\infty(P_w^X)$ and $\Delta_t \to \dot m_S$ in $L_2(P_w^{X,S})$. For the third term, writing $L_t - 1 = (\sqrt{L_t}+1)(\sqrt{L_t}-1)$ and applying Cauchy--Schwarz gives
\[
  \left|\int \varphi\Delta_t(L_t - 1)\,dP_w\right|
  \le \|\varphi\|_\infty \|\Delta_t\|_{L_2(P_w)} (\sqrt{C_w}+1)\|\sqrt{L_t}-1\|_{L_2(P_w)}
  = O(|t|) \to 0,
\]
since $\|\Delta_t\|_{L_2(P_w)} = O(1)$ and $\|\sqrt{L_t}-1\|_{L_2(P_w)} = O(|t|)$ by DQM. Consequently,
\begin{equation}
  \left.\frac{d}{dt} q(P_t)\right|_{t=0}
  = \E_w\bigl[(\varphi(X) m_S(X) - \E_w[\varphi(X) m_S(X) \mid S])\, s_w(X,S)\bigr] + \E_w\bigl[\varphi(X)\,\dot m_S(X)\bigr].
  \label{eq:path-deriv}
\end{equation}
Moreover, Cauchy--Schwarz yields $|\dot m_S(X)| \le \|s_{Y\mid X,S}\|_\infty \sigma_S(X) \le \|s_{Y\mid X,S}\|_\infty \overline{\sigma}$, so $\dot m_S \in L_\infty(P_L)$ and (with $D_S \in L_\infty(P_L)$) $\dot g = \dot m_S - D_S^\top\dot\alpha \in L_\infty(P_L^X) \subset L_2(P_L^X)$.

Writing $\E_{L,\omega}[\cdot \mid X] := \E_L[\omega\,\cdot \mid X]/\bar\omega(X)$, we have $\dot g(X) = \E_{L,\omega}[\dot m_S(X) \mid X] - c_\omega(X)^\top \dot\alpha$ and $\dot\alpha = J_\omega^{-1} \E_L[\omega Z_\omega \dot m_S(X)] = J_\omega^{-1} \E_L[\omega Z_\omega \varepsilon_{\res} s_{Y\mid X,S}]$ (since $\E_L[\omega Z_\omega \dot g(X)] = 0$ and $J_\omega \succ 0$). Using $P_w^X \ll P_L^X$ with $\rho_w = dP_w^X / dP_L^X$,
\begin{align*}
  \E_w\bigl[\varphi(X)\,\dot m_S(X)\bigr]
  &= \E_w\bigl[\varphi(X)\,\E_{L,\omega}[\dot m_S(X) \mid X]\bigr] + B_{w,\omega}^\top \dot\alpha \\
  &= \E_L\!\left[\omega(X,S)\left(\frac{\rho_w(X)}{\bar\omega(X)}\varphi(X) + B_{w,\omega}^\top J_\omega^{-1} Z_\omega\right)\varepsilon_{\res} s_{Y\mid X,S}\right]
  = \E_L\bigl[h_{w,\omega}(X,S)\varepsilon_{\res} s_{Y\mid X,S}\bigr].
\end{align*}
Because $\E[\1\{\text{labeled}\}\, f(O)] = p_{\mathrm{lab}}\,\E_L[f(O)]$ and $\E[\1\{\text{target pool}\}\, f(O)] = p_{\mathrm{tgt}}\,\E_w[f(O)]$, the candidate influence function
\[
  \psi_q(O) := \frac{\1\{\text{labeled}\}}{p_{\mathrm{lab}}}\, h_{w,\omega}(X,S)\varepsilon_{\res}
  + \frac{\1\{\text{target pool}\}}{p_{\mathrm{tgt}}}\bigl(\varphi(X) m_S(X) - \E_w[\varphi(X) m_S(X) \mid S]\bigr)
\]
satisfies $\E[\psi_q(O) s(O)] = \left.\frac{d}{dt} q(P_t)\right|_{t=0}$ (and is orthogonal to $s_{\mathrm{src}}$ since both summands have zero conditional expectation given the sample source). Under Assumption~\ref{assump:regular}, $\rho_w \in L_2(P_L^X)$, $\varphi, \psi, g \in L_\infty(P_L^X)$, $\underline{\sigma}^2 < \sigma_S^2 < \overline{\sigma}^2$, and $J_\omega \succ 0$ guarantee $\psi_q \in L_2(P)$.

To prove that each coordinate $\psi_{q,r}$ ($r \in [p]$) is canonical in $\overline{\mathcal{T}}_{\mathrm{reg}}$ (the $L_2(P)$-closure of the tangent space generated by $\mathcal{C}_{\mathrm{reg}}$), write the $r$-th row of $h_{w,\omega}(X,S)$ as $\omega(X,S)[\tilde g_r(X) + \tilde\alpha_r^\top D_S]$ with $\tilde g_r := \frac{\rho_w}{\bar\omega}\varphi_r - B_{w,\omega,r}^\top J_\omega^{-1} c_\omega \in L_2(P_L^X)$ and $\tilde\alpha_r := J_\omega^{-1} B_{w,\omega,r} \in \R^d$. Choose bounded functions $\dot g_{r,k} \in L_\infty(P_L^X)$ such that $\|\dot g_{r,k} - \tilde g_r\|_{L_2(P_L^X)} \to 0$ as $k \to \infty$, and set $d_k(X,S) := \dot g_{r,k}(X) + D_S^\top\tilde\alpha_r \in L_\infty(P_L) \cap L_\infty(P_w)$. For every $M \ge M_0$, let $v_M(X,S) := \E_L[\varepsilon_{\res}^2\1\{|\varepsilon_{\res}|\le M\} \mid X,S]$, which satisfies $c_0 \le v_M(X,S) \le \overline{\sigma}^2$ $P_L$-a.s.\ by Assumption~\ref{assump:regular}, and define the normalized truncated-residual score
\[
  s_{k,M}(O) := \frac{d_k(X,S)\,\tilde\varepsilon_M}{v_M(X,S)}, \qquad
  \tilde\varepsilon_M := \varepsilon_{\res}\1\{|\varepsilon_{\res}|\le M\} - \E_L[\varepsilon_{\res}\1\{|\varepsilon_{\res}|\le M\}\mid X,S].
\]
Put $s' := p_{\mathrm{lab}}^{-1}s_{k,M}$, $d' := p_{\mathrm{lab}}^{-1}d_k$, and $C_{k,M} := 2M\|d_k\|_\infty/(p_{\mathrm{lab}}c_0)$. Then $|s'| \le C_{k,M} < \infty$ uniformly and $\E_L[s'\mid X,S] = 0$. For sufficiently small $|t|$, consider the one-dimensional submodel keeping $P_L^{X,S}$ and $p_{\mathrm{lab}}$ fixed while setting
\[
  \frac{dP_{Y\mid X,S,t}}{dP_{Y\mid X,S}} = 1 + t s', \qquad
  \frac{dP_{w,t}^{X,S}}{dP_w^{X,S}} = 1 + \frac{t}{p_{\mathrm{tgt}}}\bigl(\varphi_r m_S - \E_w[\varphi_r m_S\mid S]\bigr).
\]
We verify that this submodel lies strictly inside the model and $\mathcal{C}_{\mathrm{reg}}$:
(i)~Both factors are strictly positive, uniformly bounded, and integrate to $1$ (with the target tilt site-centered and variationally independent of $P_L$ by Assumption~\ref{assump:regular}), and DQM holds trivially since both are linear in $t$ with bounded scores.
(ii)~Because $\E_L[\varepsilon_{\res}\tilde\varepsilon_M\mid X,S] = \E_L[\varepsilon_{\res}^2\1\{|\varepsilon_{\res}|\le M\}\mid X,S] = v_M(X,S)$, the perturbed conditional mean equals
\[
  m_{S,t}(X) = m_S(X) + t d'(X,S)\frac{\E_L[\varepsilon_{\res}\tilde\varepsilon_M\mid X,S]}{v_M(X,S)}
  = \bigl(g(X) + t p_{\mathrm{lab}}^{-1}\dot g_{r,k}(X)\bigr) + D_S^\top\bigl(\alpha + t p_{\mathrm{lab}}^{-1}\tilde\alpha_r\bigr)
\]
\emph{exactly} for every finite $M \ge M_0$; it stays inside the partially linear model ($\mathcal{G}$ admits $g + t'\dot g_{r,k}$ and $\|\alpha + t'\tilde\alpha_r\|_2 < A$ for small $|t|$), with $\Delta_t \equiv d' = \dot m_S \in L_\infty(P_w^{X,S}) \subset L_2(P_w^{X,S})$.
(iii)~With $\varepsilon_{\res,t} = \varepsilon_{\res} - td'$, $\sigma_{S,t}^2(X) = \E_L[\varepsilon_{\res}^2(1+ts')\mid X,S] - t^2(d')^2$ satisfies $\sigma_S^2(X)(1 - |t|C_{k,M}) - t^2\|d'\|_\infty^2 \le \sigma_{S,t}^2(X) \le \sigma_S^2(X)(1 + |t|C_{k,M})$, remaining strictly inside $(\underline{\sigma}^2, \overline{\sigma}^2)$ for small $|t|$ by the interior variance assumption; likewise, using $(u-v)^2 \ge \frac{1}{2}u^2 - v^2$, on $\{|\varepsilon_{\res}|\le M_0\}$ we have $|\varepsilon_{\res,t}|\le M_0+1$ for $|t|\|d'\|_\infty \le 1$, so $\E_L[\varepsilon_{\res,t}^2\1\{|\varepsilon_{\res,t}|\le M_0+1\}\mid X,S] \ge \frac{1}{2}(1-|t|C_{k,M})c_0 - t^2\|d'\|_\infty^2(1+|t|C_{k,M}) \ge c_0/8$ for small $|t|$.

Thus the submodel score $\psi_{k,M} := \frac{\1\{\text{labeled}\}}{p_{\mathrm{lab}}} s_{k,M} + \frac{\1\{\text{target pool}\}}{p_{\mathrm{tgt}}}(\varphi_r m_S - \E_w[\varphi_r m_S\mid S])$ belongs to $\mathcal{T}_{\mathrm{reg}}$. As $M \to \infty$, conditional monotone convergence gives $v_M(X,S) \uparrow \sigma_S^2(X)$ and conditional dominated convergence gives $\E_L[\varepsilon_{\res}\1\{|\varepsilon_{\res}|\le M\}\mid X,S] \to \E_L[\varepsilon_{\res}\mid X,S] = 0$ $P_L$-a.s., so $s_{k,M} \to \omega d_k \varepsilon_{\res}$ $P_L$-a.s. Since $|\E_L[\varepsilon_{\res}\1\{|\varepsilon_{\res}|\le M\}\mid X,S]| \le \sigma_S(X) \le \overline{\sigma}$ by Jensen's inequality, $|s_{k,M}| \le \frac{\|d_k\|_\infty}{c_0}(|\varepsilon_{\res}| + \overline{\sigma}) \in L_2(P_L)$, and dominated convergence yields $s_{k,M} \to \omega d_k \varepsilon_{\res}$ in $L_2(P_L)$. Finally, $\E_L[\omega^2(\dot g_{r,k} - \tilde g_r)^2\varepsilon_{\res}^2] = \E_L[\omega(\dot g_{r,k} - \tilde g_r)^2] \le \underline{\sigma}^{-2}\|\dot g_{r,k} - \tilde g_r\|_{L_2(P_L^X)}^2 \to 0$ as $k \to \infty$. Picking a diagonal sequence $(k, M_k)$ shows $\psi_{q,r} \in \overline{\mathcal{T}}_{\mathrm{reg}}$ for every $r \in [p]$, establishing that $\psi_q = \EIF(O)$ is canonical. Evaluating at a homoscedastic true law ($\sigma_S \equiv \sigma$) yields $\omega/\bar\omega = 1$, $c_\omega = c$, $Z_\omega = Z$, $J_\omega = \sigma^{-2} J_L$, and $B_{w,\omega} = B_w$, simplifying $h_{w,\omega}$ to $h_w = \rho_w \varphi + B_w^\top J_L^{-1} Z$.

\textbf{Counterexample (necessity of $J_L \succ 0$).}
Point identification $P_{\ker(J_L)} B_w = 0$ alone does not yield a well-defined canonical gradient of the form above. Take $K = 2$ equal-weight sites $S \in \{\pm 1\}$ ($w_k = \gamma_k = 1/2$), $X \sim \Unif(-1,1)$, $C := \sign(X)$, $\pi_S(X) = \frac{1}{2}\1\{S=C\}$, $\varphi = \psi = 1$, $D_S = S/\sqrt{2}$, $\alpha = a \in (-A, A)$, $g(X) = -aC/\sqrt{2}$, and $\varepsilon \sim \mathcal{N}(0,1)$. On $P_L$, $S = C$ a.s., so $m_S(X) = 0$ and every $a \in (-A, A)$ induces the exact same observed distribution on both $P_L$ and $P_w^{X,S}$. Moreover, $c(X) = C/\sqrt{2}$, $J_L = 0$, $B_w = 0$, and $q = 0$ is point-identified. Yet on the target pool, $\varphi m_S - \E_w[\varphi m_S \mid S] = -aC/\sqrt{2}$ (variance $a^2/2$) and $\varphi m_S - q = a(S-C)/\sqrt{2}$ (variance $a^2$) both depend on the unidentifiable representative $a$, violating uniqueness of the canonical gradient. Furthermore, the valid bounded fixed-$w$ target score $s_w(X,S) = C$ ($\E_w[s_w \mid S] = 0$) perturbs $B_w$ along $\dot B_w = \E_w[(D_S-c)C] = \E_w[(S-C)C/\sqrt{2}] = -1/\sqrt{2} \ne 0$, showing that the full-rank EIF formula fails under rank-deficient $J_L$ and unrestricted fixed-$w$ target perturbations leave the point-identified region.

\textbf{(b) Orthogonal bridge score.}
Writing $\hat Z = Z - \delta c$, $\hat l = l + \delta l$, $\hat\alpha = \alpha + \delta\alpha$, and $Y - l = Z^\top \alpha + \varepsilon_{\res}$,
\[
  \chi(O; \hat l, \hat c, \hat\alpha) = (Z - \delta c)\bigl(\varepsilon_{\res} - \delta l + \delta c^\top \alpha - Z^\top \delta\alpha + \delta c^\top \delta\alpha\bigr).
\]
Taking $\E_L[\cdot]$ with $(\hat l, \hat c, \hat\alpha)$ held fixed and using $\E_L[\varepsilon_{\res}\mid X,S] = 0$ and $\E_L[Z\mid X] = 0$ yields $\E_L[\chi] = -J_L\,\delta\alpha + \E_L[\delta c\,\delta l] - \E_L[\delta c\,\delta c^\top]\alpha - \E_L[\delta c\,\delta c^\top]\delta\alpha$. On the target distribution, plugging in $(\hat l, \hat\alpha)$ additionally leaves $\E_w[\varphi\delta l] + B_w^\top\delta\alpha + (\hat B_w - B_w)^\top\alpha + (\hat B_w - B_w)^\top\delta\alpha$, whose first three terms can be first order.

\textbf{Proof of Remark~\ref{rem:oc-split}.}
For $\hat\alpha_0 = (J_L+\eta I)^{-1}r$, the update $\hat\alpha_{\mathrm{OC}} = \hat\alpha_0 + (J_L+\eta I)^{-1}(r - J_L\hat\alpha_0)$ simplifies to $(J_L+\eta I)^{-2}(J_L+2\eta I)r$, giving filter $g_{\mathrm{OC}}(\lambda) = (\lambda+2\eta)(\lambda+\eta)^{-2}$. Under symmetric $K$-fold cross-fitting with fixed $J_L$ and fold scores $\hat r^{(k)}$ ($\bar r = \frac{1}{K}\sum_k \hat r^{(k)}$), $\frac{1}{K}\sum_k \bigl[\eta(J_L+\eta I)^{-2}\hat r^{(-k)} + (J_L+\eta I)^{-1}\hat r^{(k)}\bigr] = (J_L+\eta I)^{-2}(J_L+2\eta I)\bar r$ equals the full-sample estimator identically (no extra split variance). In the Gaussian model $r \sim \mathcal{N}(F\alpha, F)$ with $A > 0$, $\|\alpha\|_2 \le A$, and diagonal $F = \diag(f_j)$, estimating $b^\top \alpha$ decouples coordinatewise with worst-case MSE $A^2\sum_j (g(f_j)f_j - 1)^2 b_j^2 + \sum_j g(f_j)^2 f_j b_j^2$, uniquely minimized on positive eigenvalues $f_j > 0$ by $g_{\mathrm{ridge}}(f_j) = (f_j + A^{-2})^{-1}$ \citep{donoho1994seor} (coefficients on zero eigenvalues are non-unique). Equating $g_{\mathrm{OC}}(f;\eta) = (f+A^{-2})^{-1}$ gives $f = A^2\eta^2 - 2\eta$, which has no positive solution at $\eta = A^{-2}$ and at most one positive solution for any $\eta > 0$. Setting $\eta = A^{-2}$ and $u := A^2 f \ge 0$, the exact coordinate risk ratio is
\[
  \frac{R_{\mathrm{OC}}(f)}{R_{\mathrm{ridge}}(f)}
  = \frac{(1 + u(u+2)^2)/(u+1)^4}{1/(u+1)}
  = 1 + \frac{u}{(u+1)^2} \;\le\; \frac{5}{4},
\]
attaining its maximum $1.25$ at $u = 1$ ($f = \eta$) and converging to $1$ as $u \to 0^+$. Across multiple eigenvalues $(f_j)$, the overall risk ratio is the risk-weighted average $\frac{\sum_j w_j(1 + u_j/(1+u_j)^2)}{\sum_j w_j} \le \frac{5}{4}$ with $w_j := b_j^2/(f_j + A^{-2})$ and $u_j := A^2 f_j$, approaching $1$ as $\max_j f_j \to 0^+$.
\end{proof}

\subsection{Proof of Lemma~\ref{lem:moments}}
\label{app:moments}

\begin{proof}
By sample splitting, $\hat a$, $\hat b$, and $\hat\mu$ use disjoint individual observations across sites and are mutually independent.

\textbf{Unbiasedness.}
On $O_j$, $\Prob_A(O_j) = \Prob_B(O_j) = \kappa_j$ and $\E[h(U)] = \E[\varepsilon] = 0$, so $\E[\1\{C_{Bi}=O_j\}Y_{Bi} - \1\{C_{Ai}=O_j\}Y_{Ai}] = \kappa_j a_j$, giving $\E[\hat a_j] = a_j$. Similarly, $\E[\hat\mu] = \mu$ and $\E[\hat b] = b$.

\textbf{Covariances and Loewner bounds.}
Write $\sigma_h^2 := \Var(h(U)) \le 1$. Since $n_1 = \lfloor n/2 \rfloor \ge n/3$, $n_2 \ge n/2$, $T_2 \ge T/2$ for $n \ge 2$, and $1-\kappa-t \ge 1/2$,
\[
  \Var(\hat\mu) = \frac{\sigma_h^2 + 1 + (\kappa+t)\mu^2}{n_2(1-\kappa-t)} \le \frac{C}{n}.
\]
Setting $(\xi_{Si})_j := \kappa_j^{-1}\1\{C_{Si}=O_j\}Y_{Si}$, disjointness of $O_1,\dots,O_d$ implies $\E[\xi_{Si}\xi_{Si}^\top]$ is diagonal. Hence $\Sigma_a = \frac{1}{n_1}(\Cov(\xi_B) + \Cov(\xi_A))$ has entries
\begin{align*}
  (\Sigma_a)_{jj} &= \frac{1}{n_1}\left[\frac{(\nu_j+a_j)^2 + \nu_j^2 + 2\sigma_h^2 + 2}{\kappa_j} - (\nu_j+a_j)^2 - \nu_j^2\right], \\
  (\Sigma_a)_{jk} &= -\frac{1}{n_1}\bigl[(\nu_j+a_j)(\nu_k+a_k) + \nu_j\nu_k\bigr] \qquad (j \ne k),
\end{align*}
and obeys $\Sigma_a \preceq \frac{1}{n_1}(\E[\xi_B\xi_B^\top] + \E[\xi_A\xi_A^\top]) \preceq \frac{C}{n}\diag(\kappa_1^{-1},\dots,\kappa_d^{-1})$. For $\hat b$, $\E[V_i V_i^\top \mid C_{Bi}=\Lreg] = \diag(1-b_j^2) + bb^\top$ yields
\[
  \Sigma_b = \frac{1}{T_2}\left[\frac{1}{t}\bigl(\diag(1-b_1^2,\dots,1-b_d^2) + bb^\top\bigr) - bb^\top\right] \preceq \frac{1+B^2}{t T_2} I_d \preceq \frac{C}{T} I_d.
\]

\textbf{Exact risk expansion.}
Let $\Delta_a := \hat a - a$ and $\Delta_b := \hat b - b$. By independence and zero means, $\hat a^\top \hat b - a^\top b = b^\top\Delta_a + a^\top\Delta_b + \Delta_a^\top\Delta_b$ has pairwise uncorrelated terms, so $\E[(\hat a^\top\hat b - a^\top b)^2] = b^\top\Sigma_a b + a^\top\Sigma_b a + \tr(\Sigma_a\Sigma_b)$. Independence of $\hat\mu$ from $(\hat a, \hat b)$ gives the stated expansion of $\E[\mathcal{E}(f_{\tilde\beta})]$.
\end{proof}

\subsection{Proof of Theorem~\ref{thm:minimax}}
\label{app:thm-minimax}

\begin{proof}
We prove matching upper and lower bounds separately.

\subsubsection*{Part 1: Feasible Upper Bound (\texttt{SS-Gate})}
If $AB = 0$, then $\hat q_{\br} = a^\top b = 0$ and $\E[\mathcal{E}(f_{\hat\beta})] = H_0 \Var(\hat\mu) \le C/n$. Suppose $AB > 0$. If $\kmin = 0$ or $U_{\ind} > D$, then $\hat q_{\br} = 0$, giving $(\hat q_{\br} - a^\top b)^2 \le A^2 B^2 = D$. Otherwise, clipping onto $[-AB, AB]$ is a contraction around $a^\top b \in [-AB, AB]$, so Lemma~\ref{lem:moments} together with $0 \preceq \Sigma_a \preceq D_a := \frac{C}{n}\diag(\kappa_1^{-1},\dots,\kappa_d^{-1})$ and $0 \preceq \Sigma_b \preceq D_b := \frac{C}{T}I_d$ gives
\begin{align*}
  b^\top \Sigma_a b &\le \frac{C}{n}\sum_{j=1}^d \kappa_j^{-1} b_j^2 \le \frac{C B^2}{n\kmin}, \qquad
  a^\top \Sigma_b a \le \frac{C}{T}\|a\|_2^2 \le \frac{C A^2}{T}, \\
  \tr(\Sigma_a \Sigma_b) &= \tr(\Sigma_b^{1/2}\Sigma_a\Sigma_b^{1/2}) \le \tr(D_a^{1/2}\Sigma_b D_a^{1/2}) \le \tr(D_a D_b) = \frac{C^2 \Skappa}{nT}.
\end{align*}
Hence $\E[(\hat q_{\br} - a^\top b)^2] \le C'\min\{D, U_{\ind}\}$ in all cases. By unbiasedness and independence of $\hat\mu$ from $(\hat a, \hat b)$ (hence from $\hat q_{\br}$) and $H_0 \in [3/4, 1]$,
\[
  \sup_{\mu,\nu,h,a,b} \E\bigl[\mathcal{E}(f_{\hat\beta})\bigr]
  = \sup_{\mu,\nu,h,a,b}\left(H_0 \Var(\hat\mu) + \frac{t^2}{4H_0}\E\bigl[(\hat q_{\br} - a^\top b)^2\bigr]\right)
  \le C\left(\frac{1}{n} + \min\!\left\{D,\, \frac{B^2}{n\kmin} + \frac{A^2}{T} + \frac{\Skappa}{nT}\right\}\right).
\]

\subsubsection*{Part 2: Minimax Lower Bound}
All lower bounds act on valid subclasses of $\Mexact$ with full unsplitted data; for any fixed measurable estimator $\hat\beta$, we lower-bound its worst-case risk by the prior-average risk before taking $\inf_{\hat\beta}$.

\textbf{Step 1: Baseline and first-order terms.}
Set $c_0 = 1/2$.
\begin{enumerate}
  \item \emph{Baseline ($c/n$):} Take $a = b = \nu = h = 0$ and $\mu = \pm c_0/\sqrt{n}$ ($|\mu| < 1$ for $n \ge 2$). At most $2n$ labeled Gaussian responses depend on $\mu$, so $\KL(P_+, P_-) \le \frac{1}{2}(2n)(2c_0/\sqrt{n})^2 = 1$ ($\TV \le 1/\sqrt{2}$), while $|\beta_+^* - \beta_-^*| = 2c_0/\sqrt{n}$, yielding $\Rstar \ge c/n$.
  \item \emph{First-order bridge ($c\min\{D, \frac{B^2}{n\kmin}\}$):} Choose $j^* \in \arg\min_{j\in[d]} \kappa_j$, fix $b = B e_{j^*}$, $\mu = \nu = h = 0$, and take $a = \pm \delta e_{j^*}$. Because $m_B|_{\Rreg} = g|_{\Rreg} + a^\top V = 0$ cancels $a$ on labeled $(B,\Rreg)$ while $(A,\Rreg)$ and $(B,\Lreg)$ are unlabeled, only site $B$'s labeled $O_{j^*}$ responses ($\mathrm{Bin}(n, \kappa_{j^*})$ draws of $\mathcal{N}(\pm\delta, 1)$) depend on $a$. If $\kappa_{j^*} = 0$, set $\delta = A$: then $P_+ = P_-$ ($\KL = 0$) and $|\beta_+^* - \beta_-^*| = \frac{t}{H_0}AB$, giving $\Rstar \ge \frac{t^2}{4H_0}D$. If $\kappa_{j^*} > 0$, set $\delta = c_0\min\{A, 1/\sqrt{n\kappa_{j^*}}\}$; by the KL chain rule, $\KL(P_+, P_-) = 2n\kappa_{j^*}\delta^2 \le 1/2$, giving $\Rstar \ge c\min\{D, \frac{B^2}{n\kmin}\}$.
  \item \emph{Target sensitivity ($c\min\{D, \frac{A^2}{T}\}$):} Fix $a = A e_1$, $\mu = \nu = h = 0$, and $b = \pm \delta e_1$ with $\delta = c_0\min\{B, 1/\sqrt{T}\} \le 1/2$. Only site $B$'s $\Lreg$-region signs $V_1$ ($\mathrm{Bin}(T, t)$ draws of $\mathrm{Rad}((1\pm\delta)/2)$) depend on $b$. Since $\delta\log\frac{1+\delta}{1-\delta} \le \frac{8}{3}\delta^2$ for $|\delta| \le 1/2$, the chain rule gives $\KL(P_+, P_-) \le \frac{2}{3}T\delta^2 \le 1/6$, yielding $\Rstar \ge c\min\{D, \frac{A^2}{T}\}$.
\end{enumerate}

\textbf{Step 2: Coupling term via non-uniform correlated-sign mixture prior.}
Assume $\kmin > 0$ and $AB > 0$. Set $c_1 := 1/8$ and define
\[
  \tau := c_1\min\!\left\{AB,\, \sqrt{\frac{\Skappa}{nT}}\right\}, \qquad
  \delta_j := \tau \frac{\kappa_j^{-1}}{\Skappa}, \qquad
  u_j := \sqrt{\frac{A}{B}\delta_j}, \qquad
  v_j := \sqrt{\frac{B}{A}\delta_j}.
\]
Then $\sum_j \delta_j = \tau \le AB$, $\sum_j u_j^2 = \frac{A}{B}\tau \le A^2$, $\sum_j v_j^2 = \frac{B}{A}\tau \le B^2$, $u_j v_j = \delta_j$, $v_j \le 1/2$, and $\sum_j \kappa_j \delta_j^2 = \tau^2/\Skappa$. Fix $\mu = \nu = h = 0$, draw $S_1,\dots,S_d, S_1',\dots,S_d' \stackrel{\text{i.i.d.}}{\sim} \Unif\{\pm 1\}$, and define mixture priors:
\begin{itemize}
  \item $\pi_+$: $(a_j, b_j) = (u_j S_j, v_j S_j)$; \quad $\pi_-$: $(a_j, b_j) = (u_j S_j, -v_j S_j)$; \quad $\pi_0$: $(a_j, b_j) = (u_j S_j, v_j S_j')$.
\end{itemize}
Under $\pi_\pm$, $a^\top b = \pm \tau$ deterministically, so $\beta^* = \pm \frac{t\tau}{2H_0}$. Let $P_+, P_-, P_0$ denote the resulting marginal observation laws.

Condition on the ancillary $\sigma$-algebra $\mathcal{F}$ of all $2T$ region indicators and $(U, |W|)$, which has identical law under $\pi_+, \pi_-, \pi_0$ while leaving signs $V$ on $(B,\Lreg)$ unconditioned. Let $m_j$ be site $B$'s base count in $O_j$ and $l$ be site $B$'s total count in $\Lreg$ (no independence between $m_j$ and $l$ is assumed). Given $\mathcal{F}$, the $d$ coordinates are independent; coordinate $j$ contains $m_j$ i.i.d.\ $\mathcal{N}(a_j, 1)$ responses and $l$ i.i.d.\ $\mathrm{Rad}((1+b_j)/2)$ signs. Let $f_{\pm, j}$ and $\tilde f_{\pm, j}$ denote the respective densities for $a_j = \pm u_j$ and $b_j = \pm v_j$, and set
\[
  t_j := \frac{f_{+,j} - f_{-,j}}{f_{+,j} + f_{-,j}}, \qquad h_j := \frac{\tilde f_{+,j} - \tilde f_{-,j}}{\tilde f_{+,j} + \tilde f_{-,j}}.
\]
Expanding $p_{\pm,j}/p_{0,j}$ gives the exact bilinear likelihood ratio $p_{\pm, j}/p_{0, j} = 1 \pm t_j h_j$. For any $S_0 \sim \Unif\{\pm 1\}$, observation $Z$, and reference $Q$, Pinsker's inequality yields $\E[(\E[S_0\mid Z])^2] \le 2 I(S_0; Z) \le 2\E_{S_0}[\KL(\Prob_{Z\mid S_0} \| Q)]$. Taking $Q = \mathcal{N}(0, I_{m_j})$ and $Q = \Unif\{\pm 1\}^{\otimes l}$ (with $\frac{1+v}{2}\log(1+v)+\frac{1-v}{2}\log(1-v) \le v^2$ for $|v|\le 1/2$) gives
\[
  \E_0[t_j^2 \mid \mathcal{F}] \le \min(1, m_j u_j^2), \qquad \E_0[h_j^2 \mid \mathcal{F}] \le \min(1, 2l v_j^2).
\]
Using $\Hel^2(P,Q) := \int (\sqrt{dP}-\sqrt{dQ})^2$ and $(\sqrt{1+x}-1)^2 \le x^2$ for $x \ge -1$,
\[
  \Hel^2(P_{\pm, j\mid\mathcal{F}}, P_{0, j\mid\mathcal{F}})
  = \E_0\bigl[(\sqrt{1 \pm t_j h_j} - 1)^2 \bigm| \mathcal{F}\bigr]
  \le \E_0[t_j^2 \mid \mathcal{F}]\,\E_0[h_j^2 \mid \mathcal{F}]
  \le 2 m_j l u_j^2 v_j^2 = 2 m_j l \delta_j^2.
\]
Subadditivity of $\Hel^2$, averaging over $\mathcal{F}$ (using exact $\E[m_j l] = n(T-1)\kappa_j t \le nT\kappa_j$ since a single site-$B$ draw cannot occupy $O_j$ and $\Lreg$ simultaneously), yields
\[
  \Hel^2(P_\pm, P_0) \le 2\sum_{j=1}^d \delta_j^2 \E[m_j l] \le 2nT\sum_{j=1}^d \kappa_j \delta_j^2 = \frac{2nT\tau^2}{\Skappa} \le 2c_1^2 = \frac{1}{32}.
\]
Hence $\TV(P_+, P_-) \le \Hel(P_+, P_0) + \Hel(P_-, P_0) \le \frac{1}{2\sqrt{2}} < \frac{1}{2}$. for any fixed measurable estimator $\hat\beta$, testing $\sign(\hat\beta)$ incurs average error at least $\frac{1}{2}(1 - \TV(P_+, P_-)) > 1/4$ and excess risk at least $H_0(\frac{t\tau}{2H_0})^2$ per error, giving
\[
  \sup_{\mu,\nu,h,a,b} \E\bigl[\mathcal{E}(f_{\hat\beta})\bigr]
  \ge \frac{1}{2}\bigl(\E_{P_+}[\mathcal{E}(f_{\hat\beta})] + \E_{P_-}[\mathcal{E}(f_{\hat\beta})]\bigr)
  \ge \frac{t^2\tau^2}{8H_0}\bigl(1 - \TV(P_+, P_-)\bigr)
  \ge \frac{t^2}{16}\tau^2.
\]
Taking the infimum over $\hat\beta$ yields $\Rstar \ge \frac{t^2}{16}\tau^2 \asymp \min\!\left\{D,\, \frac{\Skappa}{nT}\right\}$.

\textbf{Step 3: Combining bounds.}
For $x := \frac{B^2}{n\kmin}$, $y := \frac{A^2}{T}$, $z := \frac{\Skappa}{nT}$, $\max\{\min(D,x),\min(D,y),\min(D,z)\} \ge \frac{1}{3}\min(D, x+y+z)$; combining with $c/n$ completes the proof.
\end{proof}

\subsection{Proof of Theorem~\ref{thm:adapt-k}}
\label{app:adapt-k}

\begin{proof}
First record an elementary binomial inverse-moment bound: for $M \sim \mathrm{Bin}(m, p)$ with $m \ge 1$ and $p \in (0,1]$, using $\frac{1}{k} \le \frac{2}{k+1}$ for $k \ge 1$,
\begin{equation}
  \E\!\left[\frac{\1\{M \ge 1\}}{M \vee 1}\right]
  \le \frac{2}{(m+1)p}\sum_{k=1}^m \binom{m+1}{k+1} p^{k+1}(1-p)^{m-k}
  \le \frac{2}{(m+1)p}.
  \label{eq:binom-inv}
\end{equation}
(Throughout, we write $M \vee 1$ in denominators multiplying $\1\{M \ge 1\}$ to avoid $0/0$.)
Recall $n_1 \ge n/3$, $n_1 + 1 > n/2$, $n_2 \ge n/2$, and $1-\kappa-t \ge 1/2$ for all $n \ge 2$.

\textbf{Baseline and Gram estimates.}
On $M_{A\Lreg} \sim \mathrm{Bin}(n_2, 1-\kappa-t)$, $\E[(\hat\mu_{\emp}-\mu)^2 \mid M_{A\Lreg}] \le \frac{\sigma_h^2+1}{M_{A\Lreg}} \le \frac{2}{M_{A\Lreg}}$ when $M_{A\Lreg} \ge 1$, and $\mu^2 \le 1$ when $M_{A\Lreg} = 0$. By \eqref{eq:binom-inv} and $(1-p)^{n_2} \le e^{-n_2 p} \le \frac{1}{n_2 p}$,
\[
  \E\bigl[(\hat\mu_{\emp} - \mu)^2\bigr] \le \frac{4}{(n_2+1)(1/2)} + \frac{2}{n_2} \le \frac{20}{n}.
\]
Similarly, $\bar H_0 := \frac{1}{2n_1}\sum_{i=1}^{n_1}(\1\{C_{Ai}\in\Lreg\cup\Rreg\} + \1\{C_{Bi}\in\Lreg\cup\Rreg\})$ averages $2n_1$ independent $\mathrm{Bernoulli}(H_0)$ indicators, and clipping onto $[3/4, 1]$ is a contraction around $H_0 \in [3/4, 1]$, so $\E[(\hat H_0 - H_0)^2] \le \Var(\bar H_0) \le \frac{1}{8n_1} \le \frac{C}{n}$.

\textbf{Adaptive bridge error.}
Write $\hat q_{\clip} := \clip(\hat a_{\emp}^\top \hat b, -AB, AB)$. If $AB = 0$, $\hat q_{\clip} = a^\top b = 0$ identically. Assume $AB > 0$. Since both $\hat q_{\clip}$ and $a^\top b$ lie in $[-AB, AB]$, clipping is a pointwise contraction that always yields $\E[(\hat q_{\clip} - a^\top b)^2] \le \min\{4D,\, \E[(\hat a_{\emp}^\top \hat b - a^\top b)^2]\}$ without any gating.

Let $\mathcal{M} := (M_{Aj}, M_{Bj})_{j=1}^d$ and $E_j := \{M_{Aj} \ge 1, M_{Bj} \ge 1\}$. Decompose $\hat a_{\emp} - a = e + d$, where $e_j := \hat a_{\emp,j} - a_j\1_{E_j}$ and $d_j := -a_j\1_{E_j^c}$. For every zero-overlap coordinate $j \in I_0$ ($\kappa_j = 0$), we have $M_{Aj} = M_{Bj} = 0$ a.s., so $\1_{E_j} = 0$, $\hat a_{\emp,j} = 0$, $e_j = 0$, and $d_j = -a_j$ a.s. For every active coordinate $j \in I_+$ ($\kappa_j > 0$), independence of $(U,\varepsilon)$ from region counts and disjointness of $O_1,\dots,O_d$ imply $\E[e \mid \mathcal{M}] = 0$ and $\E[e e^\top \mid \mathcal{M}]$ strictly diagonal (supported on $I_+$) with
\[
  \E[e_j^2 \mid \mathcal{M}] = \1_{E_j}(\sigma_h^2 + 1)\left(\frac{1}{M_{Aj} \vee 1} + \frac{1}{M_{Bj} \vee 1}\right)
  \le 2\left(\frac{\1\{M_{Aj}\ge 1\}}{M_{Aj} \vee 1} + \frac{\1\{M_{Bj}\ge 1\}}{M_{Bj} \vee 1}\right).
\]
By \eqref{eq:binom-inv}, $\E[e_j^2] \le \frac{8}{(n_1+1)\kappa_j} \le \frac{16}{n\kappa_j}$ for all $j \in I_+$, and $\Prob(E_j^c) \le 2(1-\kappa_j)^{n_1} \le 2e^{-n_1\kappa_j} \le \frac{2}{n_1\kappa_j} \le \frac{6}{n\kappa_j}$ for all $j \in I_+$.

Set $a_E := a + d = (a_j\1_{E_j})_{j=1}^d$ ($\mathcal{M}$-measurable, supported on $I_+$ a.s., with $\|a_E\|_2^2 \le \|a_{I_+}\|_2^2$ a.s.), so that $\hat a_{\emp}^\top \hat b - a^\top b = b^\top e + b^\top d + e^\top \Delta_b + a_E^\top \Delta_b$. Since $\Delta_b \perp (\mathcal{M}, e)$, $\E[\Delta_b] = 0$, $\Cov(\Delta_b) = \Sigma_b \preceq \frac{C}{T}I_d$, and $\E[e \mid \mathcal{M}] = 0$, all six pairwise cross terms vanish identically (e.g., $\E[(e^\top \Delta_b)(a_E^\top \Delta_b)] = \E[\E[e^\top \mid \mathcal{M}]\Sigma_b a_E] = 0$ and $\E[e d^\top] = 0$), yielding the exact identity
\[
  \E\bigl[(\hat a_{\emp}^\top \hat b - a^\top b)^2\bigr]
  = \E[(b^\top e)^2] + \E[(b^\top d)^2] + \tr(\Sigma_b \E[e e^\top]) + \E[a_E^\top \Sigma_b a_E].
\]
Write $b^\top d = -a_{I_0}^\top b_{I_0} - \sum_{j\in I_+} a_j b_j \1_{E_j^c}$. Applying $(u+v)^2 \le 2u^2 + 2v^2$, Cauchy--Schwarz on $I_+$ ($(\sum_{j\in I_+} a_j b_j \1_{E_j^c})^2 \le \|a_{I_+}\|_2^2 \sum_{j\in I_+} b_j^2 \1_{E_j^c}$), and $\|a_{I_+}\|_2 \le A \le 1$ gives
\begin{align*}
  \E[(b^\top d)^2] &\le 2(a_{I_0}^\top b_{I_0})^2 + \frac{12 A^2}{n}\sum_{j\in I_+}\frac{b_j^2}{\kappa_j} \le 2(a_{I_0}^\top b_{I_0})^2 + \frac{12}{n}\sum_{j\in I_+}\frac{b_j^2}{\kappa_j}, \\
  \E[(b^\top e)^2] &= \sum_{j\in I_+} b_j^2 \E[e_j^2] \le \frac{16}{n}\sum_{j\in I_+}\frac{b_j^2}{\kappa_j}, \\
  \tr(\Sigma_b \E[e e^\top]) &= \sum_{j\in I_+} (\Sigma_b)_{jj}\E[e_j^2] \le \frac{16 C \Skappa^+}{nT}, \qquad
  \E[a_E^\top \Sigma_b a_E] \le \frac{C}{T}\E[\|a_E\|_2^2] \le \frac{C\|a_{I_+}\|_2^2}{T}.
\end{align*}
Combining these bounds with the $4D$ clipping bound yields, for all choices of $(\kappa_j)_{j=1}^d$ (including $I_+ = \emptyset$ and $I_0 = \emptyset$, with empty sums equal to $0$),
\[
  \E\bigl[(\hat q_{\clip} - a^\top b)^2\bigr]
  \le C'\min\!\left\{D,\; (a_{I_0}^\top b_{I_0})^2 + \frac{1}{n}\sum_{j\in I_+}\frac{b_j^2}{\kappa_j} + \frac{\|a_{I_+}\|_2^2}{T} + \frac{\Skappa^+}{nT}\right\}.
\]

\textbf{Combining terms and part (b).}
Writing $\hat\beta_{\emp} - \beta^* = (\hat\mu_{\emp}-\mu) + \frac{t}{2H_0}(\hat q_{\clip} - a^\top b) + \frac{t\hat q_{\clip}}{2}(\frac{1}{\hat H_0} - \frac{1}{H_0})$, applying $(u+v+w)^2 \le 3(u^2+v^2+w^2)$, and using $\hat H_0, H_0 \in [3/4, 1]$ and $|\hat q_{\clip}| \le AB \le 1/2$ gives
\[
  \E\bigl[\mathcal{E}(f_{\hat\beta_{\emp}})\bigr]
  \le 3H_0 \E[(\hat\mu_{\emp}-\mu)^2] + \frac{3t^2}{4H_0}\E[(\hat q_{\clip}-a^\top b)^2] + \frac{3t^2 A^2 B^2}{4H_0(3/4)^2}\E[(\hat H_0 - H_0)^2],
\]
which establishes part~(a). For part~(b), if $I_0 = \emptyset$ then $a_{I_0}^\top b_{I_0} = 0$, $\sum_{j\in I_+} b_j^2/\kappa_j \le B^2/\kmin$, $\|a_{I_+}\|_2^2 \le A^2$, and $\Skappa^+ = \Skappa$; if $I_0 \ne \emptyset$, the $D$ cap recovers Theorem~\ref{thm:minimax}'s $O(1/n + D)$ worst-case bound, while any target-orthogonal instance ($a_{I_0}^\top b_{I_0} = 0$) drops the zero-overlap bias term completely. Note that over the full observation-compatible class (where $\mu, a_{I_+}, b$ are identified while $a_{I_0}$ satisfies $\|a_{I_0}\|_2 \le \sqrt{A^2 - \|a_{I_+}\|_2^2}$), the sharp identified interval for $\beta^* = \mu + \frac{t}{2H_0}(a_{I_+}^\top b_{I_+} + a_{I_0}^\top b_{I_0})$ has half-width $\frac{t}{2H_0}\|b_{I_0}\|_2\sqrt{A^2 - \|a_{I_+}\|_2^2}$; hence class-wide point identification (for $\|a_{I_+}\|_2 < A$) requires $b_{I_0} = 0$, strictly stronger than the pointwise condition $a_{I_0}^\top b_{I_0} = 0$. \qedhere
\end{proof}

\subsection{Proof of Theorem~\ref{thm:adapt-ab}}
\label{app:adapt-ab}

\begin{proof}
We establish the zero-prior upper bound and the matching constrained-risk lower bounds separately.

\subsubsection*{Part (a): Zero-Prior Upper Bound}
Set $K := 2\lceil 26\log n\rceil + 1 \ge 52\log n + 1$, $r := \lfloor 0.10 K\rfloor$, $\hat q_{\mathrm{lo}} := \hat q_{(r+1)}$, $\hat q_{\mathrm{hi}} := \hat q_{(K-r)}$, and $\hat q_{\med} := \hat q_{((K+1)/2)}$, and write $q := a^\top b \in [-AB, AB] \subseteq [-1/2, 1/2]$. If $n_1 < K$, then $n \le n_0$ for an absolute constant ($n_0 < 700$), and returning $\hat q_{\mathrm{adapt}} = 0$ yields $(\hat q_{\mathrm{adapt}} - q)^2 = q^2 \le 1/4 \le C/n$; combined with the $O(1/n)$ errors of $\hat\mu_{\emp}$ and $\hat H_0$ (Appendix~\ref{app:adapt-k}) this proves part~(a) for $n_1 < K$.

Assume now $n_1 \ge K$, so each block contains $m_1 := \lfloor n_1/K\rfloor \ge 1$ base samples per site, obeying $m_1 + 1 > n_1/K \ge n/(3K)$ and $m_1 \ge n_1/(2K) \ge n/(6K)$. On block $k \in [K]$, let $\mathcal{M}^{(k)} := (M_{Aj}^{(k)}, M_{Bj}^{(k)})_{j=1}^d$, $M_j^{(k)} := \min(M_{Aj}^{(k)}, M_{Bj}^{(k)})$, and $E_j^{(k)} := \{M_j^{(k)} \ge 1\}$. Decompose $\hat a_{\mathrm{pair}}^{(k)} - a = e_{\mathrm{pair}}^{(k)} + d^{(k)}$ with $e_{\mathrm{pair},j}^{(k)} := \hat a_{\mathrm{pair},j}^{(k)} - a_j\1_{E_j^{(k)}}$ and $d_j^{(k)} := -a_j\1_{E_j^{(k),c}}$, and define $a_E^{(k)} := a + d^{(k)} = (a_j\1_{E_j^{(k)}})_{j=1}^d$. For $j \in I_0$, $M_j^{(k)} = 0$, $e_{\mathrm{pair},j}^{(k)} = 0$, and $d_j^{(k)} = -a_j$ a.s. For $j \in I_+$, pairing cancels $\nu_j$, leaves $\E[e_{\mathrm{pair}}^{(k)} \mid \mathcal{M}^{(k)}] = 0$, makes $\E[e_{\mathrm{pair}}^{(k)} e_{\mathrm{pair}}^{(k)\top} \mid \mathcal{M}^{(k)}]$ strictly diagonal, and gives
\[
  \E\bigl[(e_{\mathrm{pair},j}^{(k)})^2 \bigm| \mathcal{M}^{(k)}\bigr]
  = \frac{2(\sigma_h^2 + 1)\1_{E_j^{(k)}}}{M_j^{(k)} \vee 1}
  \le 4\left(\frac{\1\{M_{Aj}^{(k)}\ge 1\}}{M_{Aj}^{(k)} \vee 1} + \frac{\1\{M_{Bj}^{(k)}\ge 1\}}{M_{Bj}^{(k)} \vee 1}\right),
\]
using $\sigma_h^2 \le 1$ and $1/\min(u,v) \le 1/u + 1/v$ for $u,v \ge 1$. Applying \eqref{eq:binom-inv} yields $\E[(e_{\mathrm{pair},j}^{(k)})^2] \le \frac{16}{(m_1+1)\kappa_j} \le \frac{48K}{n\kappa_j}$ and $\Prob(E_j^{(k),c}) \le 2(1-\kappa_j)^{m_1} \le 2e^{-m_1\kappa_j} \le \frac{12K}{n\kappa_j}$ for all $j \in I_+$.

Condition on the shared estimate $\hat b$ (independent of Half~1). Then $\hat q^{(1)},\dots,\hat q^{(K)}$ are i.i.d.\ given $\hat b$, with $\hat q^{(k)} = a_E^{(k)\top}\hat b + S_k$ and $S_k := e_{\mathrm{pair}}^{(k)\top}\hat b$. Set $\tilde q := a^\top\hat b = q + a^\top\Delta_b$, $V_{\mathrm{blk}}(\hat b) := \E[(\hat q^{(1)} - \tilde q)^2 \mid \hat b]$, and $r(\hat b)^2 := \E[(a_E^{(1)\top}\Delta_b)^2 \mid \hat b]$.

\emph{Event $E_1(\hat b)$ (median concentration).}
Let $E_1(\hat b)$ be the event that at most $r$ blocks satisfy $|\hat q^{(k)} - \tilde q| > 10\sqrt{V_{\mathrm{blk}}(\hat b)}$. By Chebyshev's inequality, each block fails with probability at most $0.01$; since $r+1 > 0.10K$, Chernoff's bound gives $\Prob(E_1(\hat b)^c \mid \hat b) \le e^{-K\,\mathrm{kl}(0.10\|0.01)} \le e^{-0.144K} \le n^{-2}$. On $E_1(\hat b)$, the order statistics $\hat q_{\mathrm{lo}}, \hat q_{\med}, \hat q_{\mathrm{hi}}$ all lie in $[\tilde q \pm 10\sqrt{V_{\mathrm{blk}}(\hat b)}]$. If the sign gate sets $\hat q_{\mathrm{adapt}} = 0$, then $\hat q_{\mathrm{lo}} \le 0 \le \hat q_{\mathrm{hi}}$ (so $0 \in [\hat q_{\mathrm{lo}}, \hat q_{\mathrm{hi}}]$), forcing $|\tilde q| \le 10\sqrt{V_{\mathrm{blk}}(\hat b)}$; otherwise $\hat q_{\mathrm{adapt}} = \clip(\hat q_{\med}, -1/2, 1/2)$ contracts toward $q \in [-1/2, 1/2]$ and gives $|\hat q_{\mathrm{adapt}} - q| \le |\hat q_{\med} - \tilde q| + |a^\top\Delta_b| \le 10\sqrt{V_{\mathrm{blk}}(\hat b)} + |a^\top\Delta_b|$. In both cases,
\[
  (\hat q_{\mathrm{adapt}} - q)^2 \le 200 V_{\mathrm{blk}}(\hat b) + 2(a^\top\Delta_b)^2 \qquad \text{on } E_1(\hat b).
\]

\emph{Event $E_{\mathrm{sign}}(\hat b)$ (automatic radius cap).}
Set $M_0(\hat b) := 80\bigl(AB + 10\,r(\hat b)\bigr)$, and let $E_{\mathrm{sign}}(\hat b)$ be the event that neither ($\hat q_{\mathrm{lo}} > 0$ and $\hat q_{\med} > M_0(\hat b)$) nor ($\hat q_{\mathrm{hi}} < 0$ and $\hat q_{\med} < -M_0(\hat b)$). Conditional on $(\mathcal{M}^{(k)}, \hat b)$, pairing splits $S_k = G_k + H_k$ into $G_k \sim \mathcal{N}(0, \sigma_k^2)$ with $\sigma_k^2 := \sum_{j:M_j^{(k)}\ge 1} \frac{2\hat b_j^2}{M_j^{(k)}}$ and an independent symmetric variable $H_k \stackrel{d}{=} -H_k$ (a sum of paired differences $h(U_{Bi}) - h(U_{Ai})$) with $\Var(H_k \mid \mathcal{M}^{(k)}, \hat b) = \sigma_h^2\sigma_k^2 \le \sigma_k^2$.

If $M_0(\hat b) = 0$, then $AB = r(\hat b) = 0$, so $a_E^{(k)\top}\hat b = 0$ a.s.\ given $\hat b$, and symmetry of $S_k$ yields $\Prob(\hat q^{(k)} > 0 \mid \hat b) \le 1/2$ and $\Prob(\hat q^{(k)} < 0 \mid \hat b) \le 1/2$. Chernoff's bound gives $\Prob(E_{\mathrm{sign}}(\hat b)^c \mid \hat b) \le 2e^{-K\,\mathrm{kl}(0.90\|0.50)} \le 2e^{-0.368K} \le 2n^{-2}$, and on $E_{\mathrm{sign}}(\hat b)$ we have $\hat q_{\mathrm{adapt}} = 0 = q$.

If $M_0(\hat b) > 0$, define $\Lambda_k := \{|a_E^{(k)\top}\Delta_b| \le 10\,r(\hat b)\}$, so $\Prob(\Lambda_k^c \mid \hat b) \le 0.01$. On $\Lambda_k$, $|\Delta_k| := |a_E^{(k)\top}\hat b| \le AB + 10\,r(\hat b) = M_0(\hat b)/80$. Partition $\mathcal{M}^{(k)}$ into Region~I ($\sigma_k \le M_0(\hat b)/10$) and Region~II ($\sigma_k > M_0(\hat b)/10$), letting $p_{\mathrm{II}} := \Prob(\text{Region II} \mid \hat b)$. On Region~I $\cap \Lambda_k$, $\E[S_k^2 \mid \mathcal{M}^{(k)}, \hat b] \le 2\sigma_k^2 \le 0.02 M_0(\hat b)^2$ and $|\hat q^{(k)}| > M_0(\hat b)$ implies $|S_k| > \frac{79}{80}M_0(\hat b)$, so Chebyshev gives $\Prob(|\hat q^{(k)}| > M_0(\hat b) \mid \mathcal{M}^{(k)}, \hat b) \le 0.02/(79/80)^2 < 0.021$. On Region~II $\cap \Lambda_k$, set $\delta := \Delta_k/\sigma_k$ ($|\delta| \le 1/8$) and $\tilde H_k := H_k/\sigma_k$; by symmetry of $\tilde H_k$ and $\Phi' \le 1/\sqrt{2\pi}$, $\E_{\tilde H_k}[\Phi(\delta + \tilde H_k)] = \frac{1}{2} + \frac{1}{2}\E_{\tilde H_k}[\Phi(\delta + \tilde H_k) - \Phi(-\delta + \tilde H_k)] \le \frac{1}{2} + \frac{|\delta|}{\sqrt{2\pi}}$, so
\[
  \Prob(\hat q^{(k)} > 0 \mid \mathcal{M}^{(k)}, \hat b)
  \le \frac{1}{2} + \frac{1}{8\sqrt{2\pi}} < 0.55.
\]
If $p_{\mathrm{II}} \le 0.60$, then $\Prob(\hat q^{(k)} > M_0(\hat b) \mid \hat b) \le 0.01 + 0.021 + 0.55(0.60) = 0.361$, so Chernoff gives $\Prob(\hat q_{\med} > M_0(\hat b) \mid \hat b) \le e^{-K\,\mathrm{kl}(0.50\|0.361)} \le e^{-0.0402K} \le n^{-2}$ (since $0.0402 \times 52 > 2$). If $p_{\mathrm{II}} > 0.60$, then $\Prob(\hat q^{(k)} > 0 \mid \hat b) \le 0.01 + (1 - p_{\mathrm{II}}) + 0.55 p_{\mathrm{II}} < 0.74$, so $\Prob(\hat q_{\mathrm{lo}} > 0 \mid \hat b) \le e^{-K\,\mathrm{kl}(0.90\|0.74)} \le e^{-0.0806K} \le n^{-2}$. Applying the identical bound to the negative tail yields $\Prob(E_{\mathrm{sign}}(\hat b)^c \mid \hat b) \le 2n^{-2}$. On $E_{\mathrm{sign}}(\hat b)$, $|\hat q_{\mathrm{adapt}}| \le M_0(\hat b)$ and $|q| \le AB \le M_0(\hat b)$, hence $(\hat q_{\mathrm{adapt}} - q)^2 \le 4M_0(\hat b)^2 \le C_1\bigl(D + r(\hat b)^2\bigr)$.

\emph{Combining via Fubini and Jensen.}
Since $(\hat q_{\mathrm{adapt}} - q)^2 \le 1$ always, combining $E_1(\hat b)$ and $E_{\mathrm{sign}}(\hat b)$ gives
\[
  \E\bigl[(\hat q_{\mathrm{adapt}} - q)^2 \bigm| \hat b\bigr]
  \le \min\bigl\{C_1(D + r(\hat b)^2),\; 200 V_{\mathrm{blk}}(\hat b) + 2(a^\top\Delta_b)^2\bigr\} + 3n^{-2}.
\]
Taking expectation over $\hat b$ and applying $\E[\min(U,V)] \le \min(\E[U], \E[V])$:
\begin{itemize}
  \item By Tonelli's theorem, $\E[r(\hat b)^2] = \E[a_E^{(1)\top}\Sigma_b a_E^{(1)}] \le \frac{C\|a_{I_+}\|_2^2}{T} \le \frac{C}{n}$.
  \item Since $d^{(1)}$ is $\mathcal{M}^{(1)}$-measurable and $\E[e_{\mathrm{pair}}^{(1)} \mid \mathcal{M}^{(1)}, \hat b] = 0$, the cross term vanishes identically: $\E[V_{\mathrm{blk}}(\hat b)] = \sum_{j\in I_+}(b_j^2 + (\Sigma_b)_{jj})\E[(e_{\mathrm{pair},j}^{(1)})^2] + \E[(\hat b^\top d^{(1)})^2]$. Writing $\hat b^\top d^{(1)} = -a_{I_0}^\top b_{I_0} - a_{I_0}^\top\Delta_{b,I_0} - \sum_{j\in I_+} a_j b_j \1_{E_j^{(1),c}} - \sum_{j\in I_+} a_j\Delta_{b,j}\1_{E_j^{(1),c}}$, applying $(u_1+u_2+u_3+u_4)^2 \le 4\sum_i u_i^2$, $\Sigma_b \preceq \frac{C}{T}I_d$, $\|a\|_2 \le A \le 1$, and Cauchy--Schwarz on $I_+$ gives
  \[
    \E[V_{\mathrm{blk}}(\hat b)] + \E[(a^\top\Delta_b)^2]
    \le C'\!\left[(a_{I_0}^\top b_{I_0})^2 + \frac{K}{n}\sum_{j\in I_+}\frac{b_j^2}{\kappa_j} + \frac{A^2}{T} + \frac{K\Skappa^+}{nT}\right].
  \]
\end{itemize}
Using $\min(D + c/n, V) \le c/n + \min(D, V)$ and $K \asymp \log(en)$, then combining with $\hat\mu_{\emp}$ and $\hat H_0$ exactly as in Appendix~\ref{app:adapt-k} (since $|\hat q_{\mathrm{adapt}}| \le 1/2$), establishes part~(a).

\subsubsection*{Part (b): Matching Logarithmic Adaptation Lower Bounds}
We apply the constrained risk inequality \citep{brown1996constrained}. For any estimator $\hat\beta$ clipped without loss of generality to $[-3/2, 3/2]$ (since $|\beta^*| \le 1 + \frac{1/4}{3/2}(1/2) = 13/12 < 3/2$ on $\Mexact$), any two laws $P_0, P_1$ with targets $0, \Delta > 0$, and any ancillary event $\mathcal{E}_{\mathrm{typ}}$ having identical probability under $P_0$ and $P_1$, write $E_0 := \sqrt{\E_{P_0}[\hat\beta^2]}$, $E_1 := \sqrt{\E_{P_1}[(\hat\beta - \Delta)^2]}$, and $I_{\mathrm{typ}} := \sqrt{\E_{P_0}[\1_{\mathcal{E}_{\mathrm{typ}}}(dP_1/dP_0)^2]}$. Cauchy--Schwarz yields
\begin{equation}
  \E_{P_1}[\hat\beta]
  = \E_{P_0}\!\left[\hat\beta\,\1_{\mathcal{E}_{\mathrm{typ}}}\frac{dP_1}{dP_0}\right] + \E_{P_1}[\hat\beta\,\1_{\mathcal{E}_{\mathrm{typ}}^c}]
  \le I_{\mathrm{typ}} E_0 + \frac{3}{2}\Prob(\mathcal{E}_{\mathrm{typ}}^c),
  \label{eq:brown-low}
\end{equation}
and hence $E_1 \ge \Delta - \E_{P_1}[\hat\beta] \ge \Delta - I_{\mathrm{typ}} E_0 - \frac{3}{2}\Prob(\mathcal{E}_{\mathrm{typ}}^c)$. Under $\sup_{\Theta(0,B_1)}\E[\mathcal{E}(f_{\hat\beta})] \le M/n$ in~(i) or $\sup_{\Theta(0,0)}\E[\mathcal{E}(f_{\hat\beta})] \le M/n$ in~(ii) ($M \ge 1$), we have $E_0 \le \sqrt{M/(H_0 n)}$.

\emph{First-order bridge channel ($x$).}
Take $j^* \in \arg\min_{j\in[d]} \kappa_j$, $P_0 := (0,0,0,0,B_1 e_{j^*}) \in \Theta(0, B_1)$ ($\beta^* = 0$), and $P_1 := (0,0,0,\delta e_{j^*}, B_1 e_{j^*}) \in \Theta(\delta, B_1)$ ($\beta^* = \Delta = \frac{t B_1 \delta}{2H_0}$), where $L_x := \log\bigl(\frac{t^2 B_1^2}{32 H_0 M \kmin}\bigr) \ge 1$ and $\delta := \sqrt{\frac{L_x}{2n\kmin}} \le 1$. With $\mathcal{E}_{\mathrm{typ}}$ the full space, only site~$B$'s $m_{j^*} \sim \mathrm{Bin}(n, \kmin)$ Gaussian draws on $O_{j^*}$ differ, giving
\[
  I^2 = \E\bigl[e^{m_{j^*}\delta^2}\bigr] = \bigl(1 + \kmin(e^{\delta^2} - 1)\bigr)^n \le e^{2n\kmin\delta^2} = e^{L_x},
\]
since $e^s - 1 \le 2s$ for $s \in [0,1]$. Thus $I E_0 \le e^{L_x/2}\sqrt{M/(H_0 n)} = \frac{t B_1}{4H_0\sqrt{2n\kmin}} = \frac{\Delta}{2\sqrt{L_x}} \le \frac{1}{2}\Delta$, yielding $E_1 \ge \frac{1}{2}\Delta$ and hence $\sup_{\Theta(\delta, B_1)}\E[\mathcal{E}(f_{\hat\beta})] \ge \frac{H_0}{4}\Delta^2 = \frac{t^2}{32 H_0}\frac{B_1^2}{n\kmin}L_x$.

\emph{Bilinear coupling channel ($z$).}
Under uniform overlap $\kappa_j = \kappa/d$ with $\Skappa = d^2/\kappa$, $z = \Skappa/(nT)$, and $\mu_m := n\kappa/d \ge 6\log(nd)$, set $\tilde L := \frac{1}{2}\log\bigl(\frac{t^2\Skappa}{64 H_0 M T}\bigr) \ge 1$, $\tau := \sqrt{\tilde L z}$, and
\[
  u := \sqrt{\frac{\tau}{d}\sqrt{\frac{tdT}{n\kappa}}}, \qquad
  v := \sqrt{\frac{\tau}{d}\sqrt{\frac{n\kappa}{tdT}}},
\]
with $A_1 := u\sqrt{d} \le 1$ and $B_1 := v\sqrt{d} \le 1/2$. Notice $uv = \tau/d$ and $\mu_m u^2 = tTv^2 = \sqrt{t\tilde L/d}$. Compare $P_0 := (0,0,0,0,0) \in \Theta(0,0)$ against the correlated-sign mixture $P_1 = \pi_+$ drawing $S_j \stackrel{\text{i.i.d.}}{\sim} \Unif\{\pm 1\}$ and setting $(a_j, b_j) = (u S_j, v S_j)$ (supported entirely on $\Theta(A_1, B_1)$, with $a^\top b = \tau$ and $\beta^* = \Delta = \frac{t\tau}{2H_0}$ deterministically). Conditioned on the ancillary $\sigma$-algebra $\mathcal{F}$ of Theorem~\ref{thm:minimax}, coordinates factorize and the per-coordinate likelihood ratio $L_j$ obeys
\[
  \E_0[L_j^2 \mid \mathcal{F}]
  = \frac{1}{2}\bigl[e^{m_j u^2}(1+v^2)^l + e^{-m_j u^2}(1-v^2)^l\bigr]
  \le \cosh(m_j u^2 + lv^2)
  \le \exp\!\left(\tfrac{1}{2}(m_j u^2 + lv^2)^2\right),
\]
using $1 \pm v^2 \le e^{\pm v^2}$ and $\cosh(s) \le e^{s^2/2}$. Let $\mathcal{E}_{\mathrm{typ}} := \{\max_{j\in[d]} m_j \le 2\mu_m,\, l \le 2tT\}$. On $\mathcal{E}_{\mathrm{typ}}$, $m_j u^2 + lv^2 \le 4\sqrt{t\tilde L/d}$, so $\sum_{j=1}^d \frac{1}{2}(m_j u^2 + lv^2)^2 \le 8t\tilde L = 2\tilde L$ ($t=1/4$), giving $I_{\mathrm{typ}} \le e^{\tilde L} = \sqrt{\frac{t^2\Skappa}{64 H_0 M T}}$ and $I_{\mathrm{typ}} E_0 \le \frac{\Delta}{4\sqrt{\tilde L}} \le \frac{1}{4}\Delta$. By multiplicative Chernoff ($\Prob(\mathrm{Bin}(m,p) > 2mp) \le e^{-mp/3}$), $\mu_m \ge 6\log(nd)$, and $\kappa \le 1/4$ (so $n \ge 24\log(nd)$), we have $\Prob(\mathcal{E}_{\mathrm{typ}}^c) \le d e^{-2\log(nd)} + e^{-T/12} \le 2n^{-2}$. Moreover, $\tilde L \ge 1$ gives $nz \ge \frac{64 H_0 M e^2}{t^2}$, so $\Delta = \frac{t\sqrt{\tilde L z}}{2H_0} \ge \frac{4e}{\sqrt{H_0}}\sqrt{\frac{M}{n}} \ge 4e\sqrt{\frac{M}{n}}$; since $M \ge 1$, $\frac{3}{2}\Prob(\mathcal{E}_{\mathrm{typ}}^c) \le 3n^{-2} < e n^{-1/2} \le \frac{1}{4}\Delta$ for all $n \ge 2$. Substituting into \eqref{eq:brown-low} yields $E_1 \ge \frac{1}{2}\Delta$ and hence $\sup_{\Theta(A_1, B_1)}\E[\mathcal{E}(f_{\hat\beta})] \ge \frac{H_0}{4}\Delta^2 = \frac{t^2}{32 H_0}\frac{\Skappa}{nT}\log\bigl(\frac{t^2\Skappa}{64 H_0 M T}\bigr)$.

\emph{Feasible asymptotic sequences.}
In~(i), take $d = 1$, fixed $B_1 \in (0,1/2]$, $\kappa_1 \asymp n^{-\gamma}$ for fixed $\gamma \in (0,1)$, and $T \ge n$; then $L_x \asymp \log n$, $A_1 \le 1$ eventually, $D = L_x x/2$, and the constrained lower bound is $\Omega(x\log n)$ against the known-radius rate $O(x)$. In~(ii), take $T = n$, $\kappa = t = 1/4$, and $d \asymp n^\xi$ for fixed $\xi \in (1/2, 2/3)$; then $\tilde L = (\xi - \frac{1}{2})\log n + O(1) \ge 1$, $n\kappa/d \ge 6\log(nd)$, $A_1^4 = 4\tilde L d^3/n^2 \to 0$, $B_1^4 = 4\tilde L d/n^2 \to 0$ (since $B_1^4 = \tau^2 \frac{n\kappa}{tdT} = \frac{\tilde L d}{tT^2}$ at $t=1/4, T=n$; both feasible eventually), $D = \tilde L z$, $x/z = 2\sqrt{\tilde L/d} \to 0$, $y/z = \frac{1}{2}\sqrt{\tilde L/d} \to 0$, and $1/n = o(z)$, yielding $\Omega(z\log n)$ against the known-radius rate $O(z)$ (notice $d = \sqrt{n}\log n$ gives only $\log\log n$, while $d = n^{2/3}/(\log n)^{1/4}$ violates $A_1 \le 1$).
\end{proof}

\subsection{Proofs of Corollaries~\ref{cor:uniform} and~\ref{cor:regime}}
\label{app:corollaries}

\begin{proof}[Proof of Corollary~\ref{cor:uniform}]
\textbf{(a)} Setting $\kappa_j = \kappa/d$ gives $\kmin = \kappa/d$ and $\Skappa = d^2/\kappa$; substituting into Theorem~\ref{thm:minimax} yields the rate.
\textbf{(b)} For $\kappa_j > 0$ summing to $\kappa$, $\kmin \le \kappa/d$ and Cauchy--Schwarz gives $d^2 = (\sum_j \kappa_j^{1/2}\kappa_j^{-1/2})^2 \le \kappa \Skappa$, so $\Skappa \ge d^2/\kappa$. Simultaneous equality holds iff $\kappa_j = \kappa/d$ for all $j$ (whereas when $\kmin = 0$ and $\kappa > 0$, both inequalities are strict: $\kmin = 0 < \kappa/d$ and $\Skappa = \infty > d^2/\kappa$). Monotonicity of $U_{\ind}$ in $\kmin^{-1}$ and $\Skappa$ concludes the proof.
\end{proof}

\begin{proof}[Proof of Corollary~\ref{cor:regime}]
\textbf{(a) Resource transition.}
With $A=1$, $d \asymp n^{0.7}$, $\kappa_j = \kappa/d$, $\kappa \asymp n^{-0.1}/4$, and $B^2 \asymp n^{-0.35}/4$, we have $\kmin \asymp n^{-0.8}$, $\Skappa \asymp n^{1.5}$, and $D \asymp n^{-0.35}$. At $N = 0$, $x \asymp n^{-0.55}$, $y = n^{-1}$, and $z \asymp n^{-0.5} \ll D$, so $z$ dominates; at $N \asymp n^{1.2}$, $z \asymp n^{-0.7} \ll x \asymp n^{-0.55}$, shifting the bottleneck to $x$.

\textbf{(b) Fixed-$d$ and non-uniform unit-norm boundaries.}
For fixed $d$, $\kmin > 0$, and $AB > 0$, $\Skappa \le d\kmin^{-1}$ yields $z = \frac{\Skappa}{nT} \le \frac{d}{Tn\kmin} = \frac{dxy}{D}$. If $x + y \ge D$, the bridge rate is already truncated: $\min\{D, x+y+z\} = D = \min\{D, x+y\}$. If $x + y < D$, then both $x < D$ and $y < D$, so $z \le d(x/D)y < dy$ and $z \le dx(y/D) < dx$, giving $z < d\min\{x,y\}$; moreover, $xy \le (x+y)^2/4$ yields $z < \frac{d}{4}(x+y)$. Hence $\min\{D, x+y+z\} \le \min\{D, x+y+d\min\{x,y\}\}$ and $\min\{D, x+y+z\} \le (1 + \frac{d}{4})\min\{D, x+y\}$ in all cases, precluding independent dominance of $z$. Rescaling $\psi|_{\Lreg\cup\Rreg}$ to $V/\sqrt{d}$ (and $g|_{\Rreg} = \mu + h(U) - a^\top V/\sqrt{d}$) rescales the bridge term in $\beta^*$ by $1/\sqrt{d}$, dividing $D, x, y, z$ all by $d$. For any (possibly non-uniform) $(\kappa_j)$ with $\kmin > 0$, $A \le 1$, and $T \ge n$, set $s_{\mathrm{avg}}^2 := \frac{\Skappa}{dn} \le \frac{1}{n\kmin} =: s_{\max}^2$. Then $z_{\mathrm{norm}} = \frac{s_{\mathrm{avg}}^2}{T}$, $x_{\mathrm{norm}} = \frac{B^2}{d}s_{\max}^2$, and $D_{\mathrm{norm}} = \frac{A^2 B^2}{d}$. If $s_{\max}^2 \le A^2$, then $z_{\mathrm{norm}} \le \frac{s_{\max}^2}{n} \le \frac{A^2}{n} \le \frac{1}{n}$; if $s_{\max}^2 > A^2$, then $x_{\mathrm{norm}} \ge D_{\mathrm{norm}}$ (strictly if $B>0$, while $D_{\mathrm{norm}} = 0$ if $B=0$), capping the bridge term at $D_{\mathrm{norm}}$. Thus $z_{\mathrm{norm}}$ can never independently dominate.

\textbf{(c) Dimension-uniform energy and $L_2$ density ratio.}
On $(B,\Lreg)$, $\E[(a^\top V)^2 \mid B, \Lreg] = a^\top(\diag(1-b_j^2) + bb^\top)a \le (1+B^2)A^2 \le 5/4$; elsewhere $\E[(a^\top V)^2] = \|a\|_2^2 \le 1$. Since $|\mu|, |\nu_j|, |h(U)| \le 1$ and $\E[\varepsilon^2] = 1$, $\E_w[Y^2] \le C$ uniformly.

For $\rho(X) = dP_w^X / dP_L^X(X)$, let $Q_0 := \Unif\{\pm 1\}^d$ and $Q_b := \bigotimes_{j=1}^d \mathrm{Rad}((1+b_j)/2)$. Then $r_b(V) := \frac{dQ_b}{dQ_0}(V) = \prod_{j=1}^d (1+b_j V_j)$ satisfies $\E_{Q_0}[r_b^2(V)] = \prod_{j=1}^d (1+b_j^2) \le e^{B^2} \le e^{1/4}$. With equal site weights, $\Prob(R=1) = 1 - t = 3/4$ and $1-\kappa-t \ge 1/2$, so $\rho(X) = (1-t)(1 + \frac{t}{1-\kappa-t}r_b(V)) \le \frac{3}{4}(1 + \frac{1}{2}r_b(V))$ on $\Lreg$, $\rho(X) \le \frac{9}{8}$ on $\Rreg$, and $\rho(X) = \frac{3}{4}$ on $O_j$. Averaging yields $\E_{P_L}[\rho^2(X)] \le C$ uniformly over all $d, (\kappa_j), A, B$.
\end{proof}

\newpage
\section{Additional Experimental Details and Studies}
\label{app:experiments}

This appendix provides the exact simulation protocols, mathematical specifications of all empirical comparators, supplementary phase-diagram and stress-test summaries, and development diagnostics for Section~\ref{sec:experiments}.

\subsection{Exact-Model Protocols and Validation}
\label{app:exp-exact}

All exact-model simulations sample multinomial region counts, Gaussian noise $\varepsilon \sim \mathcal{N}(0,1)$, and conditional Rademacher signs $V \in \{\pm 1\}^d$ directly from $\Mexact$ across $M = 3{,}000$ independent replicates with nested sample sharing across $N$. Across the $27$ positive-overlap phase-diagram configurations, empirical unclipped risks match Lemma~\ref{lem:moments} within $1.46$ MCSE. Across the $149$ positive-overlap scaling configurations (which include $8$ unit-norm rescaled designs; another $27$ designs have zero overlap), the largest discrepancy reached $3.253$ MCSE (an independent $10{,}000$-replicate check stayed within $1.044$ MCSE, and direct sampling of $U \sim \Unif(-1,1)$ with $h(U) = \sin(\pi U)$ agreed with count-level sampling within $1.28$ standardized differences). In Table~\ref{tab:exact}, \texttt{Cell} replaces empty per-site overlap cell means with $0$ while retaining Section~\ref{sec:estimator}'s known-$(\kappa,t)$ $\hat\mu$ and known $H_0$ (in the quadratic $p^2$ design, $9.19\%$ of replicate-band cells are empty on at least one site); \texttt{PL} pools all base outer-region labels while retaining \texttt{SS-Gate}'s bridge, so its baseline risk obeys $O(1/n)$ via $(u+v)^2 \le 2(u^2+v^2)$ rather than Lemma~\ref{lem:moments}'s independence.

To isolate $\Skappa$ from $\kmin$, we fix $n=20\text{k}, N=0, d=8, \kappa=0.1, \kmin=0.001, A=1, B=0.25, a=e_1, b=0.25e_1$ ($5{,}000$ paired replicates) and compare putting the remaining $0.099$ uniformly on bands $2$--$8$ ($\Skappa = 1{,}494.95$) versus $(0.001,\dots,0.001,0.093)$ ($\Skappa = 7{,}010.75$). Analytic baseline, label, and target components remain fixed at $142.82$, $377.44$, and $6.84\times 10^{-6}$, while coupling rises from $3.08$ to $10.89\times 10^{-6}$; empirically, \texttt{Raw} rises by $+5.59\pm 1.42\times 10^{-6}$ and \texttt{SS-Gate} by $+3.03\pm 1.00\times 10^{-6}$.

\begin{figure}[ht]
  \centering
  \includegraphics[width=0.90\textwidth]{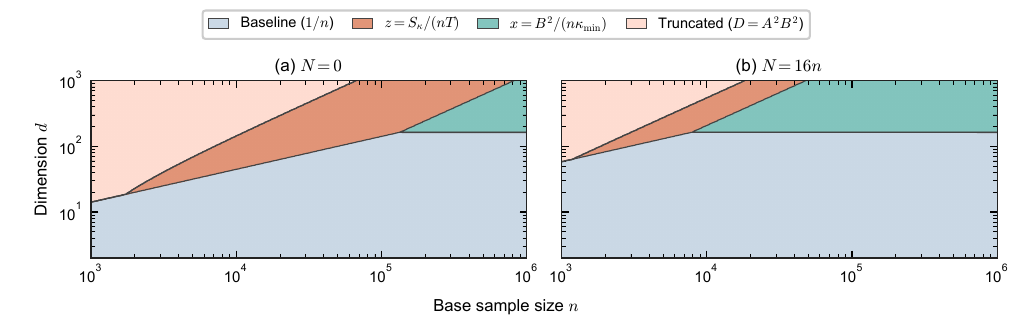}
  \caption{Analytic dominant rate between baseline $1/n$ and capped dominant bridge term $\min\{D, \max(x,y,z)\}$ ($\kappa = 0.2$, $A = 1$, $B = 0.035$) at (a) $N = 0$ and (b) $N = 16n$.}
  \label{fig:total-regime}
\end{figure}

Figure~\ref{fig:total-regime} complements Figure~\ref{fig:phase} by comparing the baseline term $1/n$ against the capped dominant bridge term $\min\{D, \max(x,y,z)\}$ on the exact analytic log-log grid ($\kappa = 0.2$, $A = 1$, $B = 0.035$) at $N = 0$ and $N = 16n$. Because $y = A^2/T \le 1/n$ always, $y$ merges cleanly into the baseline ($1/n$) region. Table~\ref{tab:app-exact} reports the $n = 100\text{k}, d = 256$ resource transition and the $n = 2\text{k}, d = 8$ baseline-shape checks ($h(U)=0$ vs.\ $\sin(\pi U)$). In Table~\ref{tab:exact}, the non-uniform quadratic-overlap profile $p^2$ assigns $\kappa_j = \kappa j^2 / \sum_{m=1}^d m^2$ ($j \in [d]$), and the canceling orientation sets $a_j = A/\sqrt{d}$ and $b_j = (-1)^{j-1} B/\sqrt{d}$ (so $a^\top b = 0$ for even $d$).

\begin{table}[ht]
  \centering
  \caption{Exact-model resource transition ($n=100\text{k}, d=256, A=1, B=.035$) and baseline-shape checks ($n=2\text{k}, d=8, A=1, B=.25$; $M=3{,}000$).}
  \label{tab:app-exact}
  \footnotesize
  \setlength{\tabcolsep}{5.5pt}
  \begin{tabular}{lrlrrr}
    \toprule
    Design & $N$ & Unit & \texttt{SS-Gate} (MCSE) & \texttt{Zero} (MCSE) & \texttt{SS-Gate} bridge (MCSE) \\
    \midrule
    Transition & $0$           & $10^{-5}$ & $4.23\ (0.12)$ & $5.52\ (0.13)$ & $1.08\ (0.04)$  \\
    Transition & $400{,}000$   & $10^{-5}$ & $3.25\ (0.09)$ & $5.52\ (0.13)$ & $0.18\ (0.01)$  \\
    Transition & $1{,}600{,}000$ & $10^{-5}$ & $3.16\ (0.08)$ & $5.52\ (0.13)$ & $0.09\ (0.004)$ \\
    \midrule
    $h(U) = 0$         & $0$       & $10^{-3}$ & $1.61\ (0.04)$ & $2.48\ (0.06)$ & $0.16\ (0.01)$  \\
    $h(U) = 0$         & $8{,}000$ & $10^{-3}$ & $1.56\ (0.04)$ & $2.48\ (0.06)$ & $0.10\ (0.004)$ \\
    \midrule
    $h(U) = \sin(\pi U)$ & $0$       & $10^{-3}$ & $2.39\ (0.06)$ & $3.23\ (0.08)$ & $0.21\ (0.01)$  \\
    $h(U) = \sin(\pi U)$ & $8{,}000$ & $10^{-3}$ & $2.34\ (0.06)$ & $3.23\ (0.08)$ & $0.14\ (0.01)$  \\
    \bottomrule
  \end{tabular}
\end{table}

Table~\ref{tab:app-zeroprior} reports the matched shared-sample evaluation of Theorems~\ref{thm:adapt-k} and~\ref{thm:adapt-ab}(a) ($M=1{,}000$ independent replicates with exact $h(U)=\sin(\pi U)$ draws). All five estimators share every generated sample: \texttt{Full} uses Theorem~\ref{thm:adapt-ab}'s exact block count $K=2\lceil 26\log n\rceil+1$ ($517$ at $n=20\text{k}$, $553$ at $n=40\text{k}$), \texttt{K21} uses a practical fixed $K=21$ blocks, \texttt{Cond} is Theorem~\ref{thm:adapt-k}'s exact estimator (known $AB$, unknown $(\kappa_j), H_0$), and \texttt{Raw}/\texttt{Zero} use empirical $\hat\mu_{\emp}, \hat H_0$. At $n \le 40\text{k}$, \texttt{Full} opens $0/1{,}000$ times and coincides with \texttt{Zero}; indeed, on the zero-overlap row ($K=553, m_1=36$), Cauchy--Schwarz bounds each block's strict sign probability given counts by $\Phi(\sqrt{\sum_j M_j/16})$ with $\E[\sum_j M_j]\le 7.2$, so by concavity and Chernoff's bound \texttt{Full}'s open probability is at most $2\exp(-553\,\mathrm{kl}(0.90\|\Phi(\sqrt{7.2/16}))) \le 4.72\times 10^{-18}$. Meanwhile, \texttt{K21} maintains $0/1{,}000$ opens on Null/Tiny, beats \texttt{Cond} under skewed cancellation ($AB = 0.200$; paired $-1.08\pm 0.21\times 10^{-4}$), and recovers active-support performance under $\kappa_1 = b_1 = 0$ (paired \texttt{K21}$-$\texttt{Zero}: $-10.22\pm 0.22\times 10^{-4}$, $9.3\times$ improvement).

\begin{table}[ht]
  \centering
  \caption{Matched shared-sample verification of Theorems~\ref{thm:adapt-k} and~\ref{thm:adapt-ab}(a): total excess risk ($\times 10^4$, MCSE in parentheses; $M=1{,}000$).}
  \label{tab:app-zeroprior}
  \footnotesize
  \setlength{\tabcolsep}{4.0pt}
  \begin{tabular}{lrrrrrrr}
    \toprule
    Design ($n, d, AB$) & \texttt{Full} & \texttt{K21} & \texttt{Cond} & \texttt{Raw} & \texttt{Zero} & \texttt{Full} open & \texttt{K21} open \\
    \midrule
    Null ($20\text{k}, 100, 0$)          & $2.21\ (0.10)$  & $2.21\ (0.10)$ & $2.21\ (0.10)$ & $3.34\ (0.15)$ & $2.21\ (0.10)$  & $0$ & $0$ \\
    Tiny ($20\text{k}, 100, 10^{-4}$)    & $2.15\ (0.09)$  & $2.15\ (0.09)$ & $2.15\ (0.09)$ & $3.34\ (0.15)$ & $2.15\ (0.09)$  & $0$ & $0$ \\
    Cancellation ($20\text{k}, 2, 0.20$) & $2.34\ (0.10)$  & $4.12\ (0.17)$ & $5.20\ (0.21)$ & $6.51\ (0.31)$ & $2.34\ (0.10)$  & $0$ & $762$ \\
    Missing band ($40\text{k}, 8, 0.25$) & $11.45\ (0.22)$ & $1.23\ (0.06)$ & $1.16\ (0.05)$ & $1.18\ (0.06)$ & $11.45\ (0.22)$ & $0$ & $1000$ \\
    \bottomrule
    \multicolumn{8}{@{}p{0.96\textwidth}@{}}{\vspace{1pt}\footnotesize\textit{Note:} Exact vectors: Null ($a=b=0, \kappa_j=.002$); Tiny ($a_j=b_j=.001, \kappa_j=.002$); Cancellation ($\kappa=(.2,.001), a=(.4,-.4), b=(.25,.25)$, so $AB=\sqrt{0.32\cdot 0.125}=0.200$); Missing band ($\kappa_1=b_1=0, \kappa_{2:8}=.2/7, a_j=1/\sqrt{8}, b_{2:8}=.25/\sqrt{7}$). Paired \texttt{Zero} matches analytic risk within $1.48$ MCSE across all four cases.}
  \end{tabular}
\end{table}

\subsection{Misspecification Stress Suite}
\label{app:exp-stress}

All six perturbation families fix $n = 2{,}000$, $N = 4{,}000$, $d = 8$, $\kappa = 0.2$, $A = 1$, $B = 0.25$, $\mu = 0.3$, $\nu_j = 0.2\cos(j-1)$, and evaluate four levels $\ell \in \{0, 1/3, 2/3, 1\}$ ($M = 2{,}000$ replicates per cell): (1) \emph{Unknown $\kappa_j$}: $\kappa_1 = \frac{\kappa}{d}(1-0.95\ell)$, using empirical $\hat\kappa_j = \max((M_{Aj}+M_{Bj})/(2n_1), 1/n_1)$; (2) \emph{Random MAR}: opposing linear propensity tilts $q_A, q_B \in [0.16, 0.8]$ across $O_j$; (3) \emph{Heteroscedastic noise}: site-$B$ standard deviation $1 + 2\ell(j-1)/(d-1)$; (4) \emph{Heavy-tailed noise}: mixture fraction $\ell$ of unit-variance $t_3$ (or $t_5$) errors; (5) \emph{Correlated $W$}: shared latent Rademacher factor with weight $0.6\ell$; and (6) \emph{Shared-baseline shift}: opposite shifts $\mu \pm \delta$ with $\delta = 0.4\ell$ on $(A,\Lreg)$ and $(B,\Rreg)$. Here \texttt{PL} pools Half-2 visible outer-region labels (distinct from Table~\ref{tab:exact}'s all-base \texttt{PL} and Table~\ref{tab:real}'s ridge-residualized \texttt{Plug-in}). Table~\ref{tab:app-stress} summarizes excess risk and paired differences at maximum severity ($\ell = 1$).

\begin{table}[ht]
  \centering
  \caption{Out-of-model stress suite excess risk ($\times 10^3$, MCSE in parentheses) at maximum severity ($\ell = 1$, $M=2{,}000$).}
  \label{tab:app-stress}
  \footnotesize
  \setlength{\tabcolsep}{5.5pt}
  \begin{tabular}{lrrrr}
    \toprule
    Perturbation ($\ell = 1$) & \texttt{PL} & \texttt{SS-Gate} & \texttt{Zero} & \texttt{SS-Gate} $-$ \texttt{PL} \\
    \midrule
    Estimated masses         & $1.15\ (0.04)$ & $2.15\ (0.07)$   & $3.17\ (0.09)$   & $1.00\ (0.06)$ \\
    Random MAR               & $1.02\ (0.03)$ & $2.05\ (0.07)$   & $3.00\ (0.09)$   & $1.03\ (0.06)$ \\
    Heteroscedastic          & $1.11\ (0.04)$ & $2.13\ (0.07)$   & $3.06\ (0.09)$   & $1.02\ (0.06)$ \\
    Student $t_5$            & $0.95\ (0.03)$ & $1.89\ (0.06)$   & $3.03\ (0.09)$   & $0.94\ (0.05)$ \\
    Correlated signs         & $1.00\ (0.03)$ & $1.91\ (0.06)$   & $3.03\ (0.09)$   & $0.91\ (0.05)$ \\
    Baseline shift ($\delta=.4$) & $1.09\ (0.04)$ & $126.59\ (0.77)$ & $106.13\ (0.70)$ & $125.51\ (0.78)$ \\
    \midrule
    Student $t_3$ (descriptive) & $1.04\ (0.08)$ & $2.40\ (0.32)$ & $3.45\ (0.31)$ & $1.36\ (0.25)$ \\
    \bottomrule
    \multicolumn{5}{@{}p{0.92\textwidth}@{}}{\vspace{1pt}\footnotesize\textit{Note:} Student $t_3$ noise has finite second moment but infinite fourth moment, so unclipped squared loss has infinite variance; its parentheses report sample dispersion ($\mathrm{sd}/\sqrt{2000}$) descriptively rather than a CLT MCSE.}
  \end{tabular}
\end{table}

\subsection{Empirical Benchmarks, Comparator Formulas, and Diagnostics}
\label{app:exp-real}

\textbf{Controlled nonlinear structural-zero benchmark.}
Regions $(\Lreg, \mathcal{O}, \Rreg)$ are drawn with probabilities $(0.55, 0.20, 0.25)$ at site $A$ and $(0.25, 0.20, 0.55)$ at site $B$; conditional on region, $X_1$ is sampled uniformly on $(-2,-0.4)$, $(-0.4,0.4)$, and $(0.4,2)$, respectively (piecewise uniform), and $X_{2:8} \sim \mathcal{N}(0, I_7)$ (shifted by $+0.85$ on $X_{3:8}$ in $(B,\Lreg)$). Outcomes follow $Y = 1.5\sin(\pi X_1/2) + 0.8X_1^2 + 0.35\cos(X_2) + S\,a^\top\psi(X) + \varepsilon$ ($\varepsilon \sim \mathcal{N}(0, 0.25^2)$, $\psi(X) = (1, \tanh(X_{2:8}))/\sqrt{8}$, $\|a\|_2 = 1$). Structural zeros enforce $\pi_A|_{\Rreg} = \pi_B|_{\Lreg} = 0$ and $\pi_0 = 0.8$ elsewhere ($n=2{,}000, N=2{,}000, M=100$). Evaluation uses an independent $50{,}000$-sample-per-site test pool; here Table~\ref{tab:real}'s \texttt{Pool} equals the equal-weight Half-2 outer-region mean (\texttt{Zero}).

\textbf{ACS, PovertyMap, and Beijing air quality.}
ACS CA/NY (2018 PUMS) predicts transformed log-wage from demographics ($n=2{,}000, N=2{,}000$), partitioned by age into $\Lreg$ ($<35$), $\mathcal{O}$ ($[35,55)$), and $\Rreg$ ($\ge 55$). PovertyMap Malawi/Kenya uses WILDS \emph{metadata} (not satellite imagery) to predict pooled wealth ($n=300, N=200$), partitioned by development nightlight quantiles. Both datasets split by group keys (household / half-degree spatial grid) into fixed development/train/test pools ($\approx 20/60/20\%$). For both, $\psi(X) \in \R^d$ is formed by PCA on the development split and rescaled to $\|\psi(X)\|_2 \le 0.5$. Labeling obeys strict structural zeros $\pi_A|_{\Rreg} = \pi_B|_{\Lreg} = 0$ with observed-region density $\pi_0 = 0.8$ and overlap multiplier $1.0$ ($M=30$ training-subsample and masking replicates on fixed test pools). Semi-synthetic responses preserve real covariates and region splits while drawing $Y = 0.5 + s a^\top\psi + \1_{\mathcal{O}} c_0^\top\psi - \1_{\Rreg} a^\top\psi + \varepsilon$ ($a = 0.8\1_d/\sqrt{d}$, $c_0 = 0.2\1_d/\sqrt{d}$, $\varepsilon \sim \mathcal{N}(0, 0.15^2)$).

On the Beijing multi-site air-quality dataset \citep{zhang2017beijing} ($n=4{,}000, N=4{,}000, \pi_0=0.8, M=40$ paired replicates), Figure~\ref{fig:app-beijing} compares \texttt{Plug-in} ($8.5\times 10^{-5} \pm 1.7\times 10^{-5}$ at multiplier $1.00$), \texttt{Sep-Ridge} ($1.92\times 10^{-4}$), \texttt{Zero} ($4.56\times 10^{-4}$), and \texttt{Quad-Ridge} ($4.0\times 10^{-5}$; observed-support \texttt{Pool} attains $5.1\times 10^{-5}$). Note that a one-round quadratic self-training baseline adds the identical term $0.25 X_u^\top X_u \theta$ to both sides of the quadratic ridge normal equation and is algebraically identical (mean difference $\le 4.2\times 10^{-16}$); we therefore report and plot it as \texttt{Quad-Ridge}.

\textbf{Comparator definitions and same-baseline ablation.}
All methods share identical site weights ($w_A = w_B = 1/2$), splits, and unlabeled covariates, with no test-label tuning ($\lambda_{\mathrm{reg}} = 1$, intercept unpenalized). On ACS/PovertyMap, let $p$ denote the pooled mean of labeled outcomes in $(A,\Lreg)$ and $(B,\Rreg)$ (\texttt{Pool}), $\hat a = (Z^\top Z + I)^{-1}Z^\top y$ the Half-1 overlap residualized ridge estimate ($\ell_{\min} = \lambda_{\min}(Z^\top Z)$), $\hat m = \frac{1}{2}(\hat\E_B[\psi\1_{\Lreg}] - \hat\E_A[\psi\1_{\Rreg}])$ from Half-2 plus $N$ unlabeled covariates, $\hat k = \max(\ell_{\min}/\lfloor n/2\rfloor, 1/n)$, $U = \frac{0.25}{n\hat k} + \frac{1}{T} + \frac{d}{nT\hat k}$, and $c = \clip(\hat a^\top \hat m, -0.5, 0.5)/\hat H_0$. Then \texttt{Pool} outputs $p$, \texttt{Clip} outputs $p + c$, and \texttt{Plug-in} outputs $p + \1\{U \le 0.25\}c$. Table~\ref{tab:app-ablation} reports the full seven-setting ACS $d=8$ same-baseline ablation. In Nonlinear SZ, \texttt{Plug-in} projects out the generic polynomial overlap baseline $[1, X_1, X_1^2, X_1^3, X_{2:8}, X_{2:8}^2]$ (no trigonometric terms) using a $10^{-4}I$ stabilization ridge before fitting $\hat a$ with $\lambda_{\mathrm{reg}}=1$, computes $\hat m = \hat\E_B[\psi\mid\Lreg] - \hat\E_B[\psi\mid\Rreg]$, and outputs $\hat\mu + \frac{\hat t}{2\hat H_0}\clip(\hat a^\top \hat m, -1, 1)$. \texttt{Sep-Ridge} fits separate site-local linear ridge models on $(1, X, \1_{\Lreg}, \1_{\Rreg}, S)$ in Nonlinear SZ (and on $(1, \psi, \1_{\Lreg}, \1_{\Rreg})$ in ACS/PovertyMap); \texttt{Shared-Ridge} pools all labeled rows across both sites without sample splitting on $(1, X, \1_{\Lreg}, \1_{\Rreg}, S, S\psi)$ in Nonlinear SZ (and with site-shift interactions on $\psi$ in ACS/PovertyMap); \texttt{Fed-Distill} trains a site-local GBDT teacher ($40$ boosting iterations, at most $10$ leaves) to pseudo-label each site's unlabeled pool (weight $0.25$) for a shared quadratic ridge student; and \texttt{Oracle (quad.)} fits a full-label ($R\equiv 1$) $3d+4$-parameter quadratic ridge ($\lambda_{\mathrm{reg}}=1$; matched nonlinear basis at $\lambda_{\mathrm{reg}}=0.1$ in Nonlinear SZ).

\begin{figure}[ht]
  \centering
  \includegraphics[width=0.92\textwidth]{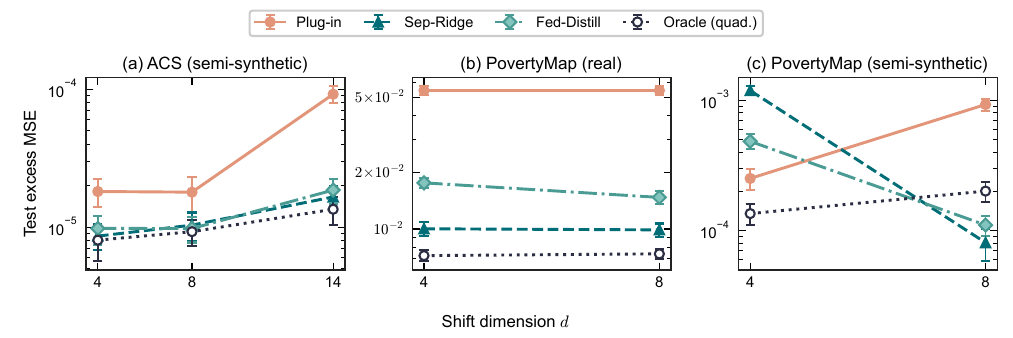}
  \caption{Supplementary dimension-scaling curves ($\pm 1$ MCSE): (a) ACS CA/NY semi-synthetic, (b) PovertyMap real, and (c) PovertyMap semi-synthetic.}
  \label{fig:app-dims}
\end{figure}

\begin{center}
  \noindent\begin{minipage}[c]{0.35\textwidth}
    \centering
    \includegraphics[width=\textwidth]{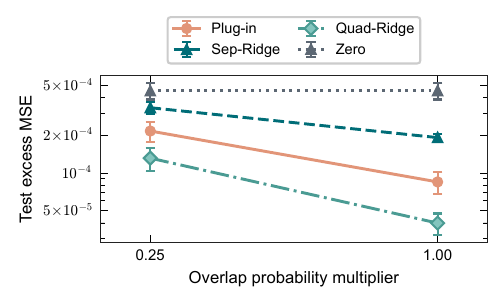}
    \captionof{figure}{Beijing air-quality test excess MSE ($\pm 1$ MCSE; $n=4\text{k}, N=4\text{k}, \pi_0=0.8$; \texttt{Quad-Ridge} coincides algebraically with one-round quadratic self-training).}
    \label{fig:app-beijing}
  \end{minipage}\hfill
  \begin{minipage}[c]{0.63\textwidth}
    \centering
    \captionof{table}{Development screening and $d=8$ working diagnostics.}
    \label{tab:app-dev}
    \scriptsize
    \setlength{\tabcolsep}{0pt}
    \begin{tabular*}{\linewidth}{@{\extracolsep{\fill}}lrrrrrrr@{}}
      \toprule
      Dataset & Ov.\ rows & Scr.\ gap & Scr.\ rank & Outer means & $d=8$ rank & $\lambda_{\min}$ & AUC \\
      \midrule
      ACS CA/NY  & $23{,}706$ & $0.00349$  & $1.97$ & $0.993$/$0.994$  & $5.98$ & $2.3\!\times\!10^{-3}$ & $0.598$ \\
      PovertyMap & $294$      & $-0.00426$ & $2.49$ & $-0.506$/$0.702$ & $2.13$ & $4.7\!\times\!10^{-8}$ & $1.000$ \\
      \bottomrule
    \end{tabular*}\par
    \vspace{4pt}
    {\raggedright\scriptsize\textit{Note:} Screening features differ from the $d=8$ PCA working basis. PovertyMap's screening residual gap is small ($-0.00426$) despite near-perfect site separability (AUC $1.000$). Outer means report labeled $A(\Lreg)/B(\Rreg)$ averages on the development split. Splits are grouped by household (ACS) and spatial grid (PovertyMap).\par}
  \end{minipage}
\end{center}

\begin{table}[ht]
  \centering
  \caption{ACS $d=8$ same-baseline ablation across seven masking settings: paired risk difference minus \texttt{Pool} ($\times 10^4$, paired MCSE in parentheses; $M=30$).}
  \label{tab:app-ablation}
  \footnotesize
  \setlength{\tabcolsep}{4.8pt}
  \begin{tabular}{lrrrrr}
    \toprule
    Setting & Open & Wage \texttt{Plug-in} & Wage \texttt{Clip} & Sim.\ \texttt{Plug-in} & Sim.\ \texttt{Clip} \\
    \midrule
    Default ($n=N=2\text{k}, \rho=0.8, \omega=1$) & $30$ & $0.14\ (0.06)$  & $0.14\ (0.06)$  & $-0.83\ (0.10)$ & $-0.83\ (0.10)$ \\
    $n = 500$                                    & $0$  & $0.00\ (0.00)$  & $-0.05\ (0.10)$ & $0.00\ (0.00)$  & $-0.68\ (0.11)$ \\
    $N = 0$                                      & $30$ & $0.14\ (0.08)$  & $0.14\ (0.08)$  & $-0.84\ (0.10)$ & $-0.84\ (0.10)$ \\
    $\rho = 0.4$                                 & $30$ & $0.25\ (0.16)$  & $0.25\ (0.16)$  & $-0.75\ (0.12)$ & $-0.75\ (0.12)$ \\
    Weak ($\omega = 0.25$)                       & $3$  & $-0.001\ (0.03)$ & $0.13\ (0.07)$ & $-0.08\ (0.06)$ & $-0.71\ (0.08)$ \\
    Uneven                                       & $6$  & $0.01\ (0.03)$  & $0.15\ (0.10)$  & $-0.19\ (0.08)$ & $-0.78\ (0.09)$ \\
    Weak and uneven                              & $0$  & $0.00\ (0.00)$  & $0.08\ (0.07)$  & $0.00\ (0.00)$  & $-0.58\ (0.06)$ \\
    \bottomrule
    \multicolumn{6}{@{}p{0.92\textwidth}@{}}{\vspace{1pt}\footnotesize\textit{Note:} Negative values improve over same-baseline \texttt{Pool}. \texttt{Open} counts gate activations out of $30$ replicates; zeros indicate exact equality between \texttt{Plug-in} and \texttt{Pool}. On PovertyMap, \texttt{Open} $= 0/840$ across all $28$ settings.}
  \end{tabular}
\end{table}

\end{document}